\documentclass[aps,prx,reprint,superscriptaddress]{revtex4-2}
\usepackage{amssymb,amsmath,bm,booktabs,endnotes,nicefrac,mathrsfs,graphicx,xcolor}
\usepackage[colorlinks=true,citecolor=magenta!100!black,linkcolor=red!90!blue,urlcolor=cyan!70!blue]{hyperref}

\begin{document}
	\title{Signatures of intermittency in active nematic turbulence}
	\author{Bikram Pal}
	\affiliation{Department of Physical Sciences, Indian Institute of Science Education and Research Kolkata, Mohanpur 741246, India}
	\affiliation{Max Planck Institute for Dynamics and Self-Organization, 37077 G\"ottingen, Germany}
	\email{bikram25052005@gmail.com}
	\author{Anikat Kankaria}
	\affiliation{International Centre for Theoretical Sciences, Tata Institute of Fundamental Research, Bangalore 560089, India}
	\email{anikat.kankaria@gmail.com}
	\date{\today}
	
	\begin{abstract}
		We show that active nematic turbulence is intermittent even without an
		energy cascade. In the Stokes limit, intermittency appears in the
		second-difference Eulerian velocity differences. When inertia is restored,
		varying the activity gives three distinct dynamical states with new scalings
		of the energy spectrum, which point towards a possible new universality in
		inertial active nematics. In one of these states, intermittency already
		appears in the first-difference increments, in both Eulerian and Lagrangian
		statistics. Furthermore, we show extreme dissipation events are concentrated 
		near $+1/2$ topological defects in the flow.
	\end{abstract}

	\maketitle
	
	\section{Introduction}

	Turbulence remains one of the major unsolved problems in classical physics,
	with a central goal of understanding the universal statistical laws that govern
	complex flows~\cite{frisch1995,pope2000}. Kolmogorov's prediction
	of a universal kinetic energy spectrum, $E(k)\sim k^{-5/3}$, for Navier--Stokes flows 
	at high Reynolds number ($Re$) remains one of the most celebrated results in the field~\cite{Kolmogorov1941,frisch1995}.

	Active fluids, although being dominated by flows at very low $Re$, provide another setting in which such statistical laws can be explored~\cite{active1,active2,active3,active4}.
	In contrast to conventional turbulence, where energy is supplied by external forcing, dense active systems such as bacterial suspensions,
	microtubule--motor mixtures, and living cells can spontaneously generate chaotic and vortical flows through internally generated active 
	stresses~\cite{AlertReview2022,Sanchez2012,MarchettiReview2013,WensinkPNAS2012,ThampiYeomans2016,active6,active7}.
	
	In recent years, mainly two classes of continuum models have been used 
	to study active turbulence. Phenomenological flocking models, 
	such as the Toner--Tu--Swift--Hohenberg (TTSH)
	equation--that contain self-advection, exhibit non-universal scaling~\cite{WensinkPNAS2012,DunkelPRL2013,SlomkaDunkel2015,BratanovPNAS2015}.
	These scaling behaviors depend on specific model parameters, such as activity,
	or governed by the Reynolds number at active scales \cite{kunalsandip}.
	
	The second class is active nematic hydrodynamics~\cite{doostmohammadi}, where orientational order is 
	described by a nematic tensor field \(Q_{ij}\), which treats two opposite 
	orientations as equivalent due to head-tail symmetry. Unlike Toner–Tu models, 
	active nematics have no preferred direction of self-propulsion, and the nematic 
	order is advected by the fluid velocity. 
	In this case, gradients of the active nematic stress drive the fluid flow, 
	while the flow, in turn, advects and distorts the nematic order.

	\begin{figure*}[t]
		\centering
		\includegraphics[width=\linewidth]{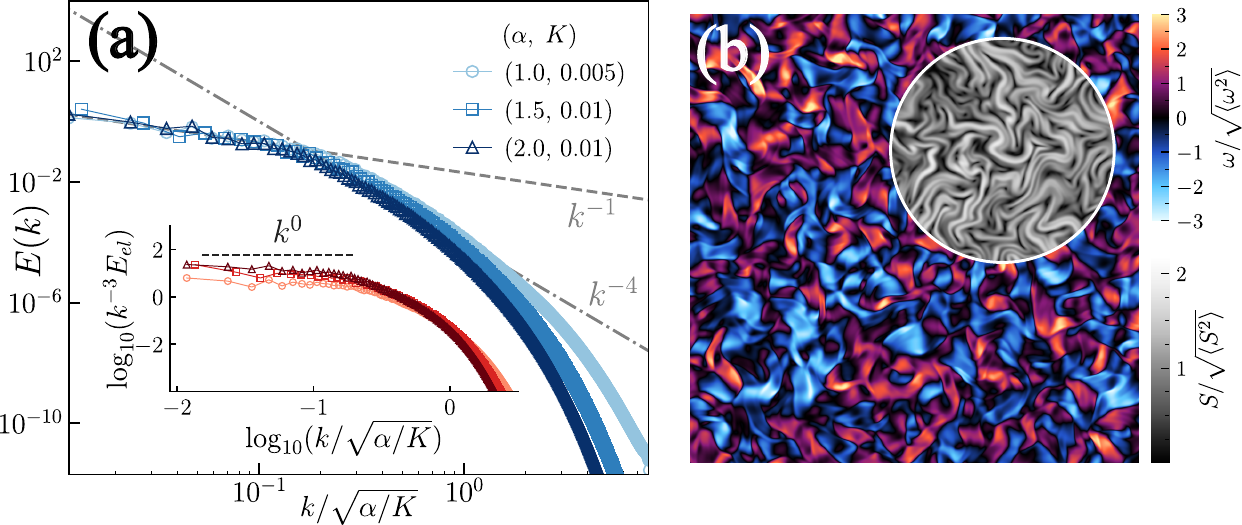}
		\caption{Spectral scaling and flow visualization in the Stokes limit. (a) Main: Log-log plot of energy spectra $E(k)$ versus $k\sqrt{K/\alpha}$ for different $(\alpha, K)$ pairs (see legend). Energy spectra is arbitrarily normalised to show scaling in both regimes. The dashed line correspond to $k^{-1}$ and the dashed-dot line denote $k^{-4}$ scaling. Inset: Log-log plot of compensated elastic energy spectra $k^{-3}E_{\rm el}(k)$ versus $k\sqrt{K/\alpha}$. The horizontal dashed line denote $k^0$ scaling. 
		(b) Main: pseudo-color plot of normalised vorticity field, $\omega$ for ($\alpha,K$)=($1.0,0.005$) in zoomed domain of length $L=6\pi$. Inset: pseudo-color plot of normalised scalar nematic order parameter $S=\sqrt{2\,\rm{Tr}(Q^2)}$.}
		\label{fig:1}
	\end{figure*}

	In the Stokes limit, for a minimal defect-free model of active nematics 
	(without flow alignment), the energy injected by activity is dissipated 
	at the same scale, and there is no energy transfer between scales~\cite{AlertNatPhys2020}. 
	Simulations of the full nematohydrodynamic equations also find no hydrodynamic cascade~\cite{Urzay2017,Carenza2020},
	although elastic stresses can still transfer some energy from small to large
	scales at intermediate wavenumbers~\cite{Carenza2020}. Furthermore, 
	in the Stokes regime, $E(k)\sim k^{-1}$ at large length scales (small $k$), 
	and $E(k)\sim k^{-4}$ at small scales~\cite{AlertNatPhys2020,giomi}. 
	These exponents were shown to be robust against changes in the system parameters and 
	perhaps define a distinct low-$Re$ universality class~\cite{AlertNatPhys2020,AlertReview2022}.
	
	However, what happens when inertia is restored 
	is non-trivial and remains debated~\cite{Saghatchi2022,Koch2021,RoraiToschiPagonabarraga2022}. 
	In polar active fluids, advection and other nonlinear terms lead to non-universal
	scaling~\cite{BratanovPNAS2015}. In active nematics, sufficiently high activity drives 
	energy transfer towards large scales~\cite{Koch2021}. More recently, it is found that, 
	in extensile, strongly flow-aligning nematics, activity alone can trigger hydrodynamic
	turbulence with an inverse cascade~\cite{RoraiToschiPagonabarraga2022}.
	Furthermore, inertia can also restore Kolmogorov scaling in a 
	\textit{vortex-condensate phase} shown in ref.~\cite{Saghatchi2022}.
	Despite these developments, a systematic understanding of the spectral scaling, 
	statistics of underlying flow, energy transfer across scales and energy exchange between the 
	velocity and nematic fields remains unclear.

	With the restoration of inertia comes a natural question: does the flow 
	also inherit the hallmark signature of inertial turbulence--intermittency? 
	In three-dimensional inertial turbulence, the nonlinear transfers among scales
	is accompanied by intermittent fluctuations,
	which appear as anomalous scaling of the velocity structure-function~\cite{frisch1995}.
	In two dimensions, by contrast, the inverse energy cascade is essentially
	non-intermittent~\cite{Boffetta2012}, therefore, the presence of transfer alone does
	not guarantee intermittency. In active flows, the search for intermittency 
	has produced mixed results~\cite{Urzay2017,Mukherjee2023,Halder2026}. 
	Wensink \emph{et al.} reported Gaussian statistics with no intermittency~\cite{WensinkPNAS2012},
	whereas Liu and Lin~I reported clear multiscaling~\cite{LiuI2012}.
	Recently, Kiran \emph{et al.} showed that TTSH active turbulence crosses over
	from monofractal to multiscaling statistics, with saturating high-order
	exponents, above a critical activity~\cite{KiranPRL2025}. As this
	transition is tied to the self-advective nonlinearity of polar models, it
	remains unclear whether inertia alone can generate intermittency in active
	nematics, and also whether the cascade-free Stokes
	limit~\cite{AlertNatPhys2020} is intermittent at all. 

	\begin{figure}[t]
		\centering
		\includegraphics[width=\linewidth]{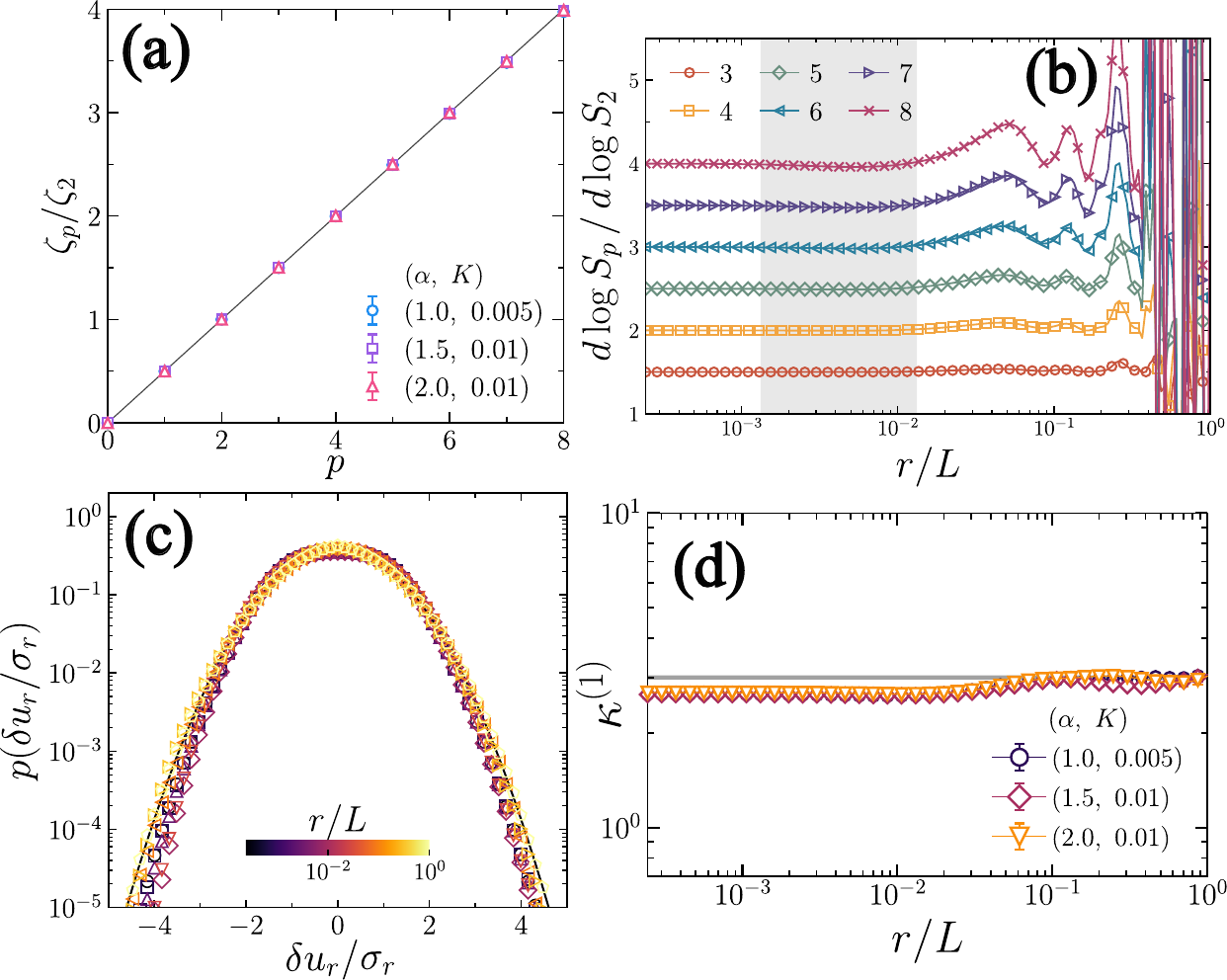}
		\caption{
		Eulerian first-difference statistics in the Stokes limit. (a) Equal-time velocity scaling exponents obtained using ESS for different $(\alpha,K)$ pairs (see legend). Solid line denotes the non-intermittent, monofractal prediction.
		(b) Local slope of equal-time velocity 
		structure functions (under ESS assumption) as a function
		of dimensionless separation $r/L$. The shaded region depicts fitting regime. 
		(c) Probability distribution function (p.d.f.) of normalised (by their individual standard deviation) velocity increments corresponding to different dimensionless separation $r/L$ (colors in log scale).
		Solid curve denotes Gaussian distribution.
		(d) Kurtosis of first difference increments as a function of dimensionless separation $r/L$ for different $(\alpha,K)$ pairs (see legend). Solid horizontal line denote $\kappa^{(1)}=3$ which is the
		Gaussian prediction. Panel (b) and (c) are shown for $(\alpha,K)=(1.0,0.005)$.
		}
		\label{fig:2}
	\end{figure}
	
	\section{Model and definitions}
		
	To address the questions raised above, we consider the active nemato-hydrodynamic model ~\cite{SimhaRamaswamy2002,marenduzzo,ThampiYeomans2016,doostmohammadi,AlertNatPhys2020}. 
	It couples the second order nematic order tensor $Q_{ij}=q_0(n_i n_j-\delta_{ij}/2)$ 
	to an incompressible
	velocity field through hydrodynamic, passive, and active stresses. Here, 
	$q_0$ is the magnitude of the orientational order, $\delta_{ij}$ is Kronecker delta
	and $n_i$ is the director field. We use the Landau--de Gennes free energy is given by 
	\begin{align}
		F = \int d^2r\,[\frac{K}{2}(\partial_k Q_{ij})^2 +\frac{A}{2}Q_{ij}Q_{ji}\nonumber\\ 
		+\frac{B}{3}Q_{ij}Q_{jk}Q_{ki} +\frac{C}{4}(Q_{ij}Q_{ji})^2]
	\end{align}
	where $K$ is elastic constant; $A$, $B$, and $C$ are
	Landau coefficients that control the local nematic order and its
	stability. The relaxation of the nematic orientational order is 
	governed by molecular field tensor
	$H_{ij} = -(\delta F/\delta Q_{ij}) + (\delta_{ij}/2)\,\mathrm{Tr}(\delta F/\delta Q_{kl})$.
	The equations of motion for the nematic order parameter, $Q_{ij}$, 
	and the velocity field $u_i$ read
	\begin{align}
		(\partial_t + u_k\partial_k)Q_{ij} - S_{ij} &= \Gamma H_{ij},
		\label{eq:Q}\\
		(\partial_t + u_k\partial_k)u_i &= \frac{1}{\rho}\partial_j\Pi_{ij}
		- \mu u_i, \label{eq:u}\\
		\partial_k u_k &= 0. \label{eq:incompressibility}
	\end{align}
	Here $\Gamma$ is the rotational diffusivity, $\rho$ the fluid density,
	$\xi$ is flow-aligning parameter, 
	\begin{align*}
		S_{ij}&= (\xi E_{ik} + \Omega_{ik})(Q_{kj} + \delta_{kj}/2)
		\\&+ (Q_{ik}+\delta_{ik}/2)(\xi E_{kj}-\Omega_{kj})
		\\&- 2\xi(Q_{ij}+\delta_{ij}/2)(Q_{kl}\partial_k u_l)
	\end{align*}
	is the co-rotation term, 
	where $E_{ik}$ and $\Omega_{ik}$ are the strain-rate and vorticity
	tensors, respectively. Furthermore, $\Pi_{ij}$ is the stress tensor and 
	is a sum of hydrodynamic, passive nematic, and active nematic contributions
	$\Pi_{ij} = \Pi^{\rm hydro}_{ij} + \Pi^{\rm passive}_{ij} +
	\Pi^{\rm active}_{ij}$ where $\Pi^{\rm hydro}_{ij} = -P\delta_{ij} + 2\eta E_{ij}$, 
	\begin{align*}
		\Pi^{\rm passive}_{ij} 
		&= 2\xi(Q_{ij}+\delta_{ij}/2)(Q_{kl}H_{lk})-\xi H_{ik}(Q_{kj}+\delta_{kj}/2)\\
		&- \xi(Q_{ik}+\delta_{ik}/2)H_{kj}-\partial_i Q_{kl}   (\delta F/\delta\partial_j Q_{lk})\\
		&+ Q_{ik}H_{kj} - H_{ik}Q_{kj},
	\end{align*}
	and $\Pi^{\rm active}_{ij} = -\alpha Q_{ij}$. Here, $\alpha$ is the
	activity parameter and $\alpha \ge 0$ ($\le 0$) corresponds to a
	extensile (contractile) active nematic. Moreover, we incorporate a linear 
	friction term, $-\mu u_i$, to phenomenologically capture substrate friction 
	in experimental systems such as epithelial monolayers and bacterial colonies, 
	where active nematics are in contact with a solid substrate~\cite{ThampiSubstrateFriction2014}.

	We use state-of-the-art direct numerical simulations (DNSs) to solve eqs.~\eqref{eq:Q}--\eqref{eq:incompressibility} on a two-dimensional periodic domain.
	We solve for both Stokes limit 
	(where we ignore inertia) and an inertial regime (where momentum 
	equation including advection is retained) with 
	$Re_\lambda\approx200$~\cite{note1}. 
	In the inertial regime, friction balances the inertial energy transfer 
	and allows the system to settle into a non-equilibrium steady state. 
	However, we ignore this term in the Stokes limit since viscous dissipation alone is sufficient.
	For details of numerical method and simulation parameters, we refer the reader 
	to the supplement material~\cite{SM}.

	\begin{figure}[b]
		\centering
		\includegraphics[width=\linewidth]{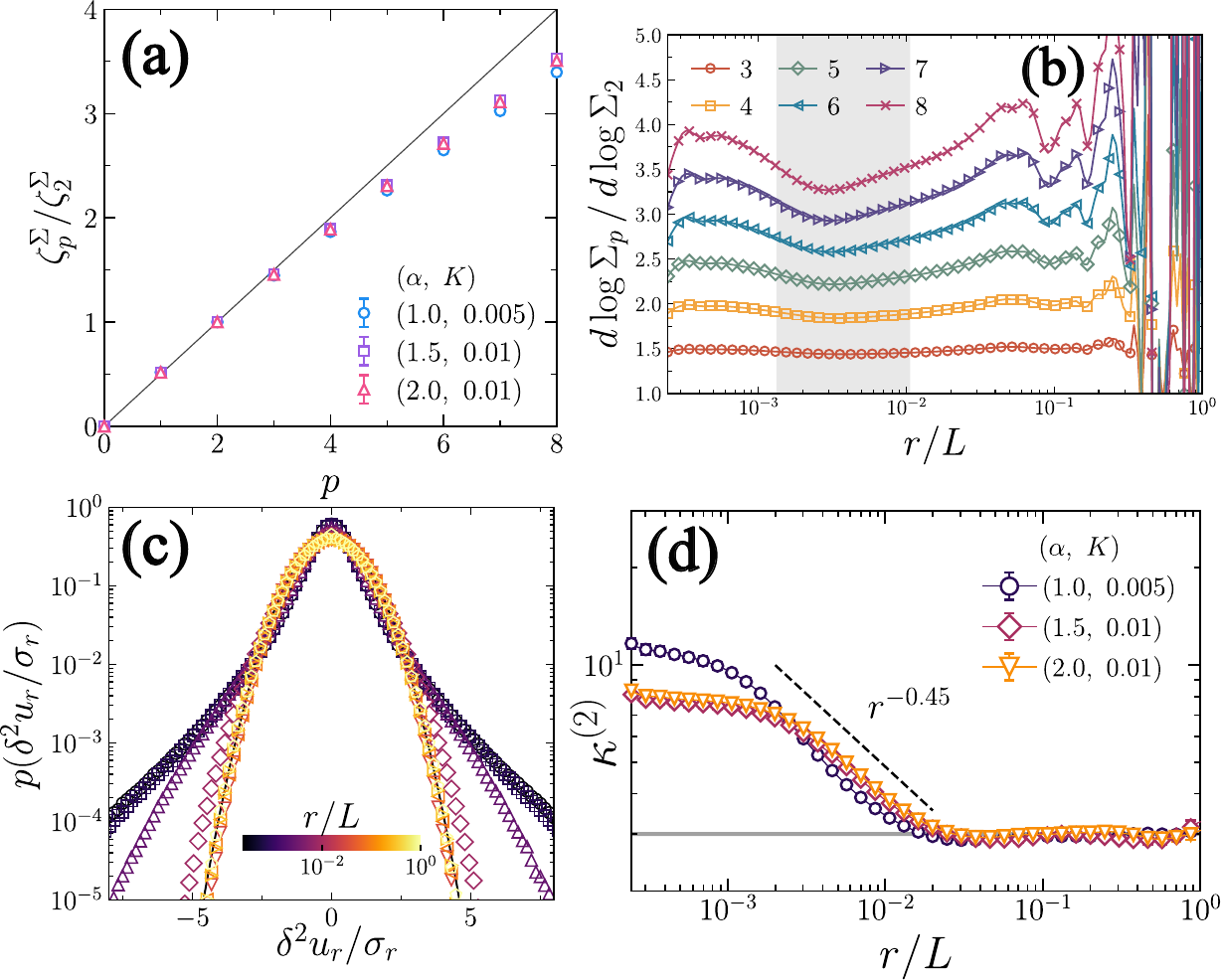}
		\caption{
			Eulerian second-difference statistics in the Stokes limit. (a) Equal-time second-difference velocity scaling exponents of obtained using ESS for different $(\alpha,K)$ pairs (see legend). Solid line denotes the non-intermittent, monofractal prediction.
			(b) Local slope of second-difference equal-time velocity 
			structure functions (under ESS assumption) as a function
			of dimensionless separation $r/L$. The shaded region depicts fitting regime. 
			(c) Probability distribution function (p.d.f.) of normalised (by their individual standard deviation) second-difference velocity increments corresponding to different dimensionless separation $r/L$ (colors in log scale).
			Solid curve denotes Gaussian distribution.
			(d) Kurtosis of second difference increments as a function of dimensionless separation $r/L$ for different $(\alpha,K)$ pairs (see legend). Solid horizontal line denote $\kappa^{(2)}=3$ which is the
			Gaussian prediction. Panel (b) and (c) are shown for $(\alpha,K)=(1.0,0.005)$.
			}
		\label{fig:2a}
	\end{figure}

	\section{The Stokes limit}
	
	In the stokes limit, where there are no nonlinear transfers, we start by examining the
	spectral scaling of kinetic energy spectra $E(k)$ and elastic energy spectra $E_{\rm el}(k)$,
	\begin{align}
		E(k)&:=\frac{1}{2}\int_{\mathbb R^2}|\hat{\mathbf u}(\mathbf q)|^2\delta(|\mathbf q|-k)\,d^2q,\\
		E_{\mathrm{el}}(k)&:=\frac{K}{2}\int_{\mathbb R^2}q^2\,|\hat{\mathbf Q}(\mathbf q)|^2\delta(|\mathbf q|-k)\,d^2q.
	\end{align}
	Figure~\ref{fig:1}(a) shows that the kinetic energy spectrum scales 
	as $k^{-1}$ at large scales and $k^{-4}$ at small scales, in agreement 
	with the predictions of existing literature~\cite{AlertNatPhys2020}. 
	The elastic energy spectrum, on the other hand, exhibits a $k^3$ scaling at 
	large scales, as indicated by the plateau at small wavenumbers in the 
	compensated elastic energy spectrum. 
	Together, these results provide a benchmark for our numerical 
	results against the established spectral scaling of active nematics.
	Figure~\ref{fig:1}(b) further illustrates the vorticity field (in main panel) 
	alongside the normalised scalar nematic order parameter field 
	(shown in the circular inset).
	These are qualitatively in excellent agreement
	with recent experimental and numerical studies~\cite{Pearce2026,Memarian09082023,Yeomans08122025}. 
	The temporal
	evolution of these fields is available as a movie (can be found here~\cite{video1}) along with 
	Lagrangian particle trajectories in the flow.

	\subsection{Eulerian Intermittency}
	
	To investigate intermittency, we follow the usual prescription used widely in
	inertial turbulence~\cite{Chorin2006,frisch1995,pope2000}: to define 
	equal-time velocity structure function $S_p(r)$ in the Eulerian picture,
	\begin{equation}
		S_p(r) := \big\langle |\delta u_r|^p \big\rangle\sim r^{\zeta_p},
		\label{eq:Sp}
	\end{equation}
	where $\delta u_r = \big[u(\mathbf{x}+\mathbf{r}) - u(\mathbf{x})\big]\cdot
	\hat{\mathbf{r}}$ with $\hat{\mathbf{r}}=\mathbf{r}/r$ and $\zeta_p$ is the
	equal-time
	Eulerian velocity scaling exponent. It is possible to make a reasonable prediction
	of $\zeta_2$ using Wiener--Khinchin theorem, that provides a leading order behavior of
	$S_2(r)$ for an isotropic flow,
	\begin{equation}
		S_2(r)\sim \int dk\,E(k)\,[1-J_0(kr)].
	\end{equation}
	Here, $J_0$ Bessel function of the first kind of order zero. At large scales, 
	$E(k)\sim k^{-1}$ yields $S_2(r)\sim \ln(r)$, which does not correspond to 
	a power-law scaling.
	At small scales, where $E(k)\sim k^{-4}$, the flow is sufficiently 
	smooth and for a kinetic energy spectrum $E(k)\sim k^{-\gamma}$, 
	yields $S_2(r)\sim r^{\gamma-1}$ (that is, $S_2(r)\sim r^3$).
	However, as $\gamma>3$, at sufficiently small $r$, this contribution is subdominant 
	to the leading analytic contribution, $S_2(r)\sim r^2$, which follows 
	directly from a Taylor expansion of the smooth velocity field. 
	As a result, we expect $\zeta_2=2$ and our results matches with this prediction
	(refer to Fig.~\ref{fig:S5} in additional figures in~\cite{SM}).

	To obtain the higher-order exponents, we use the extended 
	self-similarity (ESS) procedure. We first compute the structure functions 
	$S_p(r)$ and then determine the local slopes $d\log S_p(r)/d\log S_2(r)$. 
	The ratio of scaling exponents is then obtained as,
	\begin{equation}
		\zeta_p/\zeta_2
		:=\langle d\log S_p(r)/d\log S_2(r)\rangle.
	\end{equation}
	Here, $\langle\cdot\rangle$ denotes an average over the range of 
	$r$ where the local slopes are nearly constant, as shown in Fig.~\ref{fig:2}(b).
	Unless stated otherwise, all reported exponents and error-bars 
	were determined using mean and standard deviation (respectively) of 
	measurements from $100$ snapshots of the flow field. It is well known that
	the ESS procedure improves the error-bars and allows to obtain a 
	scaling range of nearly a decade~\cite{benziESS,Chakraborty2010}.

	\begin{figure}[t]
		\centering
		\includegraphics[width=\linewidth]{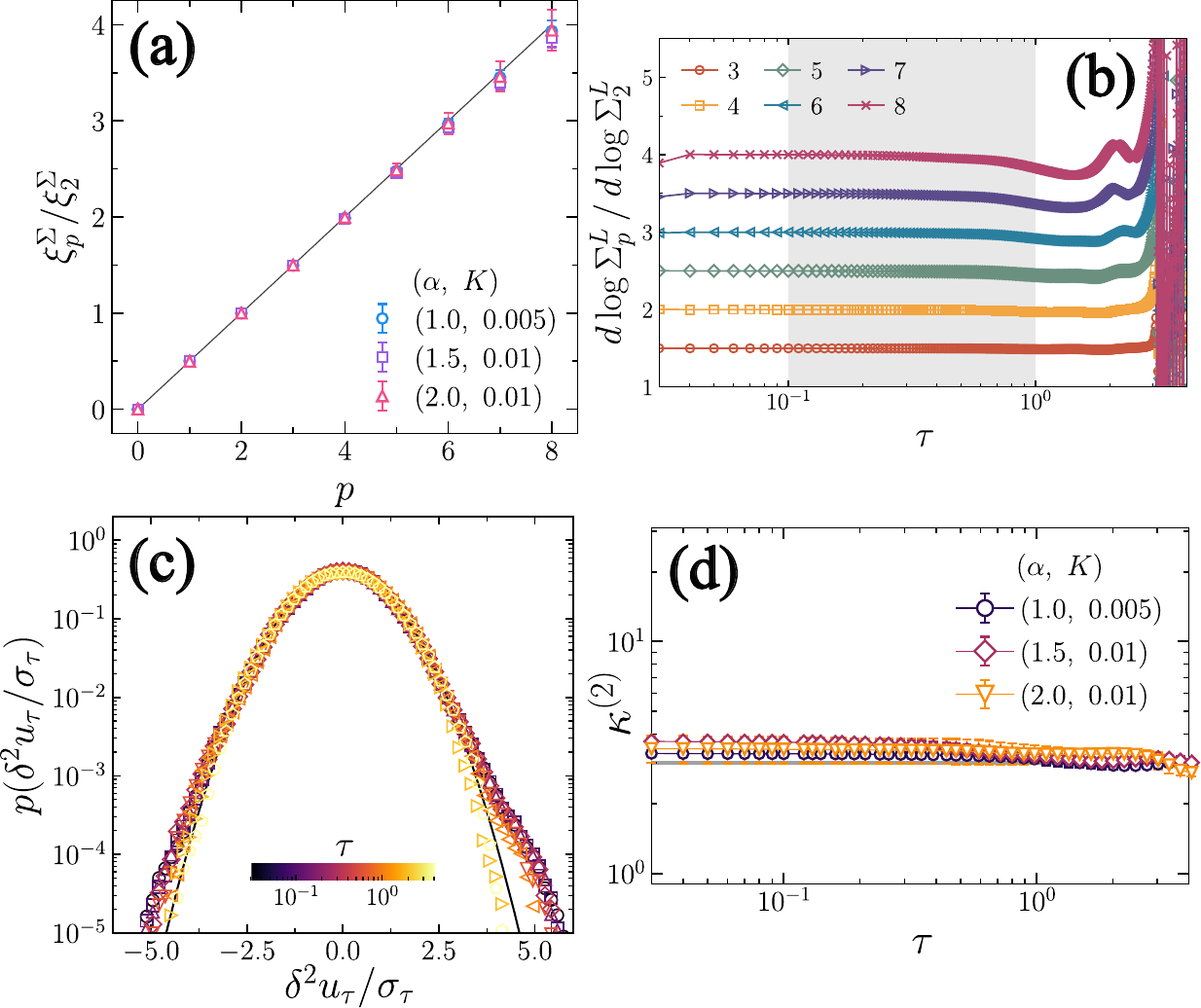}
		\caption{
			Lagrangian second-difference statistics in the Stokes limit. (a) Lagrangian second-difference velocity scaling exponents of obtained using ESS for different $(\alpha,K)$ pairs (see legend). Solid line denotes the non-intermittent, monofractal prediction.
			(b) Local slope of second-difference Lagrangian velocity 
			structure functions (under ESS assumption) as a function
			of time lag $\tau$. The shaded region depicts fitting regime. 
			(c) Probability distribution function (p.d.f.) of normalised (by their individual standard deviation) second-difference Lagrangian velocity increments corresponding to different time lags $\tau$ (colors in log scale).
			Solid curve denotes Gaussian distribution.
			(d) Kurtosis of second difference Lagrangian velocity increments as a function of time lag $\tau$ for different $(\alpha,K)$ pairs (see legend). Solid horizontal line denote $\kappa^{(2)}=3$ which is the
			Gaussian prediction. Panel (b) and (c) are shown for $(\alpha,K)=(1.0,0.005)$.
			}
		\label{fig:3}
	\end{figure}
	
	Figure~\ref{fig:2}(a) shows $\zeta_p/\zeta_2$ as a function of $p$, 
	that obeys a monofractal, non-intermittent prediction 
	$\zeta_p/\zeta_2=p/2$. This picture is further supported in the statistics 
	of velocity increments. Figure~\ref{fig:2}(c) shows the p.d.f.s of 
	velocity increments $\delta u_r$, normalised by their standard deviations, 
	for different separations $r$, all of which follow a Gaussian distribution. 
	Furthermore, the kurtosis of $\delta u_r$, 
	$\kappa^{(1)}\simeq3$, for 
	all values of $r$, as shown in figure~\ref{fig:2}(d). This indicates an absence 
	of intermittency, atleast in its conventional form, in the present system, 
	in contrast to its well-established presence in inertial turbulence~\cite{intermittency}.

	\begin{figure*}[t]
		\centering
		\includegraphics[width=\linewidth]{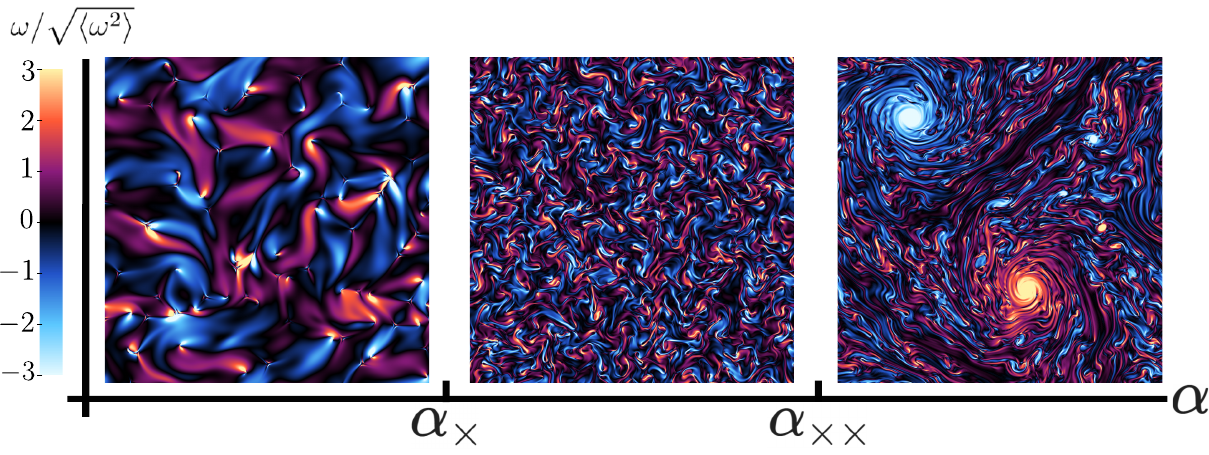}
		\caption{Emergent dynamical states in inertial active nematics at
			$Re_\lambda\approx200$. Pseudo-color plots of the normalised vorticity
			field for increasing activity $\alpha$ ($\alpha>0$). (Left) Inertial dilute-defect (IDD)
			phase at $\alpha=0.01$ ($\alpha\lesssim\alpha_\times$), where individual
			$\pm1/2$ defects are clearly visible. (Center) Inertial defect-chaos (IDC) phase
			at $\alpha=0.15$ ($\alpha_\times\lesssim\alpha\lesssim\alpha_{\times\times}$),
			where the defect density is higher and individual defects can no longer be
			distinguished. (Right) Inertial vortex-condensate (IVC) phase at $\alpha=5.0$
			($\alpha\gtrsim\alpha_{\times\times}$), where a few intense, extended vortices
			appear. The left and center panels show a domain of size $L=10\pi$, whereas the right 
			panel shows a smaller domain (of a resolved simulation) of size $L=2\pi$ to provide 
			better resolution. The transitions occur at
			$\alpha_\times\simeq0.05$ and $\alpha_{\times\times}\simeq0.5$.}
		\label{fig:4}
	\end{figure*} 
	
	However, somewhat counterintuitively, this picture does not close the story. 
	A recent study shows, intermittency in sub-leading contributions can be 
	completely masked by the leading analytic contributions in sufficiently 
	smooth elastic turbulence, where $E(k)\sim k^{-4}$~\cite{Rosti2024}. This can be
	understood, when we do a Taylor expansion of $\delta u_r$ (corresponding to an
	energy spectra $E(k)\sim k^{-\gamma}$) for sufficiently small $r$,
	\begin{equation}
		\langle \delta u_r\rangle \sim \tilde{A}\,r + \tilde{B}\,r^h + \text{h.o.t.},
		\label{eq:expansion}
	\end{equation}
	for some $A,\,B$ independent of $r$ and $h=(\gamma-1)/2>1$. The first velocity difference, 
	$\delta u_r$'s moments, probes intermittency in the leading contribution (if present).
	For $h>1$, clearly the $Br^h$ becomes sub-leading to $Ar$ and therefore we define, 
	the second velocity difference, $\delta^2 u_r$, 
	\begin{equation}
		\delta^2 u_r
		:=
		\big[u(\mathbf{x}+\mathbf{r})-2u(\mathbf{x})
		+u(\mathbf{x}-\mathbf{r})\big]\cdot\hat{\mathbf r},
	\end{equation}
	that isolates the  
	sub-leading contribution by exactly eliminating the leading analytic term. 
	Hence, we define the $p$-th order second difference equal-time velocity 
	structure function,
	\begin{equation}
		\Sigma_p(r)
		:=
		\big\langle |\delta^2 u_r|^p\big\rangle
		\sim r^{\zeta_p^\Sigma},
		\label{eq:Sigmap}
	\end{equation}
	where $\zeta_p^\Sigma$ is the $p$-th order second-difference Eulerian velocity exponent.
	In our case, one expects $\zeta_2^\Sigma=3$, which is in agreement with 
	our numerical results (refer to Fig.~\ref{fig:S5} in additional figures in~\cite{SM}).

	Figure~\ref{fig:2a}(a) shows  
	$\zeta_p^\Sigma/\zeta_2^\Sigma$ as a function of $p$, that exhibit a clear 
	departure from the monofractal prediction. This departure is also evident 
	in the local slopes (see figure~\ref{fig:2a}(b)), which show a systematic 
	deviation from non-intermittent scaling. Additional evidence comes from the 
	p.d.f.s of the second-difference velocity increments (normalised by their 
	standard deviations), that show fat tails at small $r$ and 
	progressively approach a Gaussian distribution at large $r$. Consistently, 
	the kurtosis of these distributions, $\kappa^{(2)}(r)$, displays 
	clear non-Gaussian signatures at small $r$ and approaches the Gaussian 
	value $\kappa^{(2)}=3$ as $r$ increases. Furthermore, the kurtosis follows 
	a power-law scaling $\kappa^{(2)}\sim r^{-\beta}$, with $\beta\simeq 0.45$. 
	This is significantly larger than the corresponding exponent $\beta\simeq 0.12$~\cite{note2}
	reported for the kurtosis of first-order velocity increments in three-dimensional 
	inertial turbulence~\cite{DNS1,DNS2}.
	
	Taken together, these results suggest that, much like in elastic turbulence, 
	intermittency in sufficiently smooth flows manifests primarily in the sub-leading 
	contributions to the structure functions. However, the picture so far has been 
	entirely Eulerian; hence comes the next natural question: 
	does this intermittency persist in the Lagrangian description?

	\subsection{Lagrangian intermittency}
	
	While the Eulerian description investigates flow at fixed location in space, 
	the Lagrangian description follows fluid particles along their trajectories. 
	In inertial turbulence, intermittency in Lagrangian description
	is well established~\cite{Mordant2001,Biferale2004,Arneodo2008} and 
	is relevant to transport, mixing, and dispersion~\cite{ToschiBodenschatz2009,WuLibchaber2000,
	Mukherjee2021,SinghMukherjeeRay2022}.
	This naturally motivates us to find whether the intermittency observed in 
	the second-difference Eulerian statistics persists in the Lagrangian framework. 
	To investigate this, we track tracer trajectories \(\bm{x}(t)\), that obey
	$\dot{\bm{x}}(t)=\bm{u}(\bm{x}(t),t),$
	with arbitrary initial positions $\bm{x}(0)=\bm{x}_0$. For each tracer, 
	the Lagrangian velocity is denoted by $\bm{v}(t)=\bm{u}(\bm{x}(t),t)$.
	
	In analogy with the Eulerian prescription, we define the $p$-th order
	first- and second-difference Lagrangian structure function as
	\begin{align}
		S^{L}_p(\tau)&:=\sum_i\langle|\delta v_\tau^{(i)}|^p\rangle\sim \tau^{\xi_p},\\
		\Sigma^{L}_p(\tau)&:=\sum_i\langle|\delta^2 v_\tau^{(i)}|^p\rangle\sim \tau^{\xi^\Sigma_p},
	\end{align}
	where $i$ labels the Cartesian components,
	$\delta v_\tau^{(i)}=v^{(i)}(t+\tau)-v^{(i)}(t)$, 
	$\delta^2 v_\tau^{(i)}=v^{(i)}(t+\tau)+v^{(i)}(t-\tau)-2v^{(i)}(t)$, 
	and $\xi_p,\,\xi^\Sigma_p$ are the corresponding first- and second-difference
	Lagrangian scaling exponents respectively.
	
	\begin{figure*}[t]
		\centering
		\includegraphics[width=\linewidth]{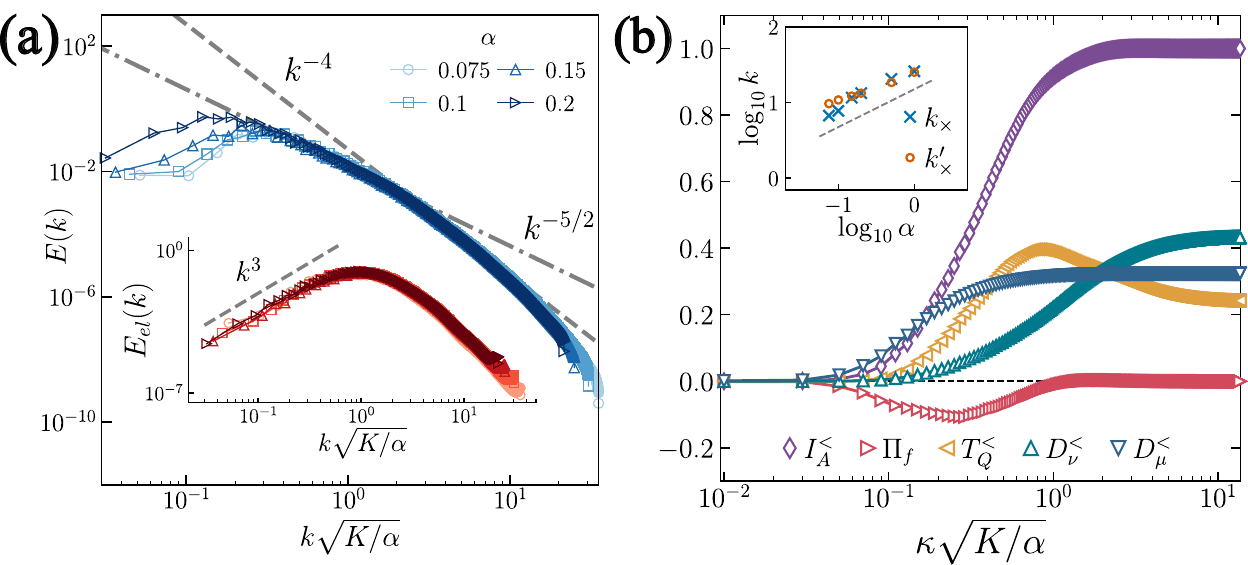}
		\caption{
		Kinetic energy spectra and cumulative energy budget of inertial active nematics in IDC phase. 
		(a) Main: Log-log plot of energy spectra $E(k)$ versus $k\sqrt{K/\alpha}$ for different $\alpha$. The dashed line correspond to $k^{-4}$ and the dashed-dot line denote $k^{-5/2}$ scaling. Inset: Log-log plot of elastic energy spectra $E_{\rm el}(k)$ versus $k\sqrt{K/\alpha}$. The dashed line denote $k^3$ scaling. Both spectra are arbitrarily normalised for better a visual representation.
		(b) Main : Linear-log plot of different cumulative budget contributions (see legend) as a function of $\kappa\sqrt{K/\alpha}$ of $\alpha=0.2$. All cumulative contributions are normalised by $\varepsilon_{\rm act}$ (defined in main text). Inset: Log-log plot of crossover wavenumbers versus $\alpha$. Crosses($\times$) mark $k_\times$,
		where the kinetic energy spectrum changes from 
		$k^{-5/2}$ to $k^{-4}$, and circles($\circ$) mark $k'_\times$,
		where the negative flux $\Pi_f$ vanishes. The dashed line shows $\sqrt{\alpha}$.
		}
		\label{fig:spectra}
	\end{figure*}

	The first-order Lagrangian statistics reveal no signature of intermittency---the 
	scaling exponents follow the monofractal, non-intermittent prediction $\xi_p=p$, while 
	the Lagrangian velocity-increment p.d.f.s remain Gaussian and the kurtosis stays 
	close to $3$(refer to Fig.~\ref{fig:S1} in additional figures in~\cite{SM}).
	
	Figure~\ref{fig:3} shows that, unlike the Eulerian case, 
	the second-difference Lagrangian statistics, also do not exhibit intermittency. 
	The exponent ratios $\xi_p^\Sigma/\xi_2^\Sigma$ exhibit a clear 
	monofractal scaling $p/2$, as shown in figure~\ref{fig:3}(a). This is also 
	supported by the local slopes of $\Sigma^L_p$ against $\Sigma^L_2$ as a function of
	$\tau$, which 
	show clear plateau at $p/2$ over nearly a decade (see figure~\ref{fig:3}(b)). 
	The p.d.f.s of the normalised second-difference velocity increments, 
	$\delta^2 v_\tau$, are Gaussian and the kurtosis 
	$\kappa^{(2)}$ remains close $3$ which can be seen figure~\ref{fig:3}(c) and figure~\ref{fig:3}(d).

	In inertial fluid turbulence, Eulerian and Lagrangian scaling exponents 
	are connected through bridge relations derived within the multifractal 
	formalism, which have been shown to describe the relation between of first-difference 
	velocity scaling exponents. However, this framework breaks down for smooth flows, 
	corresponding to a Eulerian H\"older exponent $h=1$. Moreover, to the best of 
	our knowledge, no analogous theoretical framework exists for establishing 
	bridge relations between Eulerian and Lagrangian second-difference scaling 
	exponents in smooth flows. In this context, the qualitatively different 
	intermittency behaviour observed in our Eulerian and Lagrangian statistics 
	is intriguing, and it points towards a possible ``broken link 
	between space and time'', as previously reported in elastic 
	turbulence~\cite{FoggiRota2025,Garg2021}. Interestingly, these 
	studies have also reported smooth velocity fields at small scales, 
	alongside intermittency in Eulerian second-difference statistics.

	\section{Inertial active nematics}
	
	Over the past two decades, considerable effort has been devoted to understand 
	the dynamics of active nematics in the Stokes limit through analytical arguments, 
	numerical studies, and experiments. However, when inertia is restored, it opens up a
	completely new paradigm of flows where the statistical laws might be completely different.
	To date, only a limited number of studies have addressed this regime. 
	In this section, we turn on inertia and investigate how varying the activity 
	affects the statistical properties and organisation of the flow. In this context
	we would like to recall the reader to the presence of substrate friction.
	
	We begin by exploring different activity regimes at a moderately high Reynolds 
	number $(Re_\lambda\simeq 200)$. Previous studies of activity-driven dynamics 
	in the Stokes limit have revealed the presence of universal statistical properties 
	within distinct emergent dynamical states and transitions between them~\cite{Hillebrand2025,MartinezPrat2019,Samui2021,defectcollapse,defectstat}.
	In inertial active nematics, varying the activity gives rise to three qualitatively 
	distinct dynamical states, as illustrated by the pseudocolor plots of normalized 
	vorticity in Fig.~\ref{fig:4}. 
	
	When $0\lesssim\alpha\lesssim\alpha_\times$ , 
	we obtain a low defect density regime where the geometry of the flow is dominated 
	by the structure of topological defects present in the systems. As evident from 
	Fig.~\ref{fig:4}, the characteristic geometries of the $\pm 1/2$ defects are 
	clearly identifiable. We refer to this regime as the inertial dilute-defect (IDD) phase.
	
	As the activity increases further, such that $\alpha_{\times}\lesssim\alpha\lesssim\alpha_{\times\times}$, 
	the system enters an intermediate regime characterised by a moderately 
	high defect density, where individual defect structures are no longer 
	clearly distinguishable. Instead, we observe a collection of filament-like 
	vorticity patches with oppositely signed lobes, that correspond to the 
	characteristic flow structures generated by self propelled $+1/2$ defects 
	(refer to Fig.~\ref{fig:S2} in additional figures in~\cite{SM}).
	We identify this regime as the 
	inertial defect-chaos (IDC) phase. A Temporal evolution of the normalised vorticity 
	fields of this state can be found here~\cite{video2}.
	
	At very high activity, $\alpha\gtrsim\alpha_{\times\times}$, the flow enters 
	a vortex-condensate-like regime. Smaller vortical structures locally coalesce 
	into a few intense, extended coherent vortices, that appear as bright vorticity blobs 
	in Fig.~\ref{fig:4}. Interestingly, we find that a pair of $+1/2$ defects reside at 
	the centres of these blobs. These are embedded in a filamentary background of 
	elongated, winding vortical structures, that highlights the coexistence of large-scale 
	coherent vortices.
	Qualitatively similar condensate-like structures 
	have previously been reported in active nematics in the absence of substrate friction~\cite{Saghatchi2022}. 
	We refer to this regime as the inertial vortex-condensate (IVC) phase.

	Once we identify these three dynamical regimes, next we focus on the 
	intermediate IDC phase. This phase exhibits an interplay between 
	topological defects and filamentary vortical structures and hence 
	provides a natural setting to investigate intermittency and 
	nonlinear energy-transfer processes. Unless stated otherwise, all 
	subsequent results pertain to this regime.
	
	Next we investigate spectral 
	properties of this phase. Figure~\ref{fig:spectra}(a) shows the kinetic energy spectrum, 
	that scales as $k^{-5/2}$ at large scales, followed by $k^{-4}$ at small scales.
	The elastic energy spectrum scales as $k^{3}$ at large scales, shown 
	in the inset of Fig.~\ref{fig:spectra}(a).
	These scalings remain robust upon varying the system size, 
	spatial (and temporal) resolution, and friction. This perhaps points towards 
	a new universality in inertial active turbulence, analogous to the 
	universal scaling behaviour observed in the Stokes limit.
	
	In the IVC phase, we observe the same spectral scalings as in the IDC phase, 
	in contrast to the results reported for frictionless systems, where the 
	condensate exhibits a Kolmogorov-like $k^{-5/3}$ spectrum~\cite{Saghatchi2022}.
	On the other hand, the IDD phase shows a distinct kinetic energy spectrum 
	that scales as $k^{-3}$ across the resolved wavenumber range, unlike the IDC 
	and IVC phases, which exhibit a crossover between two distinct regimes. 
	(refer to Fig.~\ref{fig:S3} and Fig.~\ref{fig:S4} in additional figures in~\cite{SM}).

	\subsection{Nonlinear energy transfers}
	
	\begin{figure}[t]
		\centering
		\includegraphics[width=\linewidth]{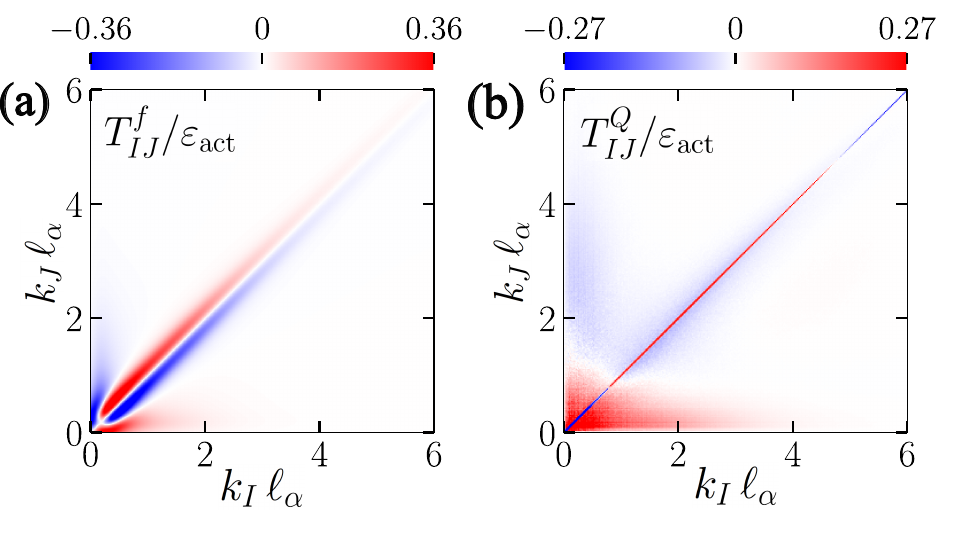}
		\caption{Nonlinear energy transfer in the IDC phase of inertial active nematics for 
			$\alpha= 0.2$. (a) Shell-to-shell normalised advective transfer $T^f_{IJ}$
			from velocity shell $I$ to velocity shell $J$. Positive (in red) denotes a 
			gain in $J$.
			(b) Shell-to-shell normalised nematic transfer $T^Q_{IJ}$ between nematic 
			shell $I$ and velocity shell $J$. Positive (in red) denotes a loss of energy from
			$J$ shell of velocity field to a gain to the $I$ shell of the nematic field.
			In both panels, the wavenumbers are made dimensionless using
			$\ell_\alpha=\sqrt{K/\alpha}$.}
		\label{fig:budget}
	\end{figure}

	With inertia restored, nonlinear couplings between Fourier modes mediate 
	energy transfer not only across velocity modes but also between the velocity 
	and nematic fields. To characterize the transfer of energy across spatial scales, 
	we Fourier transform Eq.\eqref{eq:u} to obtain the mode-wise kinetic-energy budget,
	\begin{equation}
		\partial_t E(\bm k)
		= T_f(\bm k)-T_Q(\bm k)
		+I_A(\bm k)-D_\nu(\bm k)-D_\mu(\bm k).
		\label{eq:specbud}
	\end{equation}
	Here, $T_f(\bm k)$ denotes the nonlinear advective transfer of kinetic energy 
	among Fourier modes and $T_Q(\bm k)$ denotes the energy exchange between 
	the velocity and nematic fields mediated by the passive nematic stress. 
	The term $I_A(\bm k)$ represents the scale-dependent injection of kinetic energy 
	by active stress, and $D_\nu(\bm k)$, $D_\mu(\bm k)$ denote the viscous and 
	frictional dissipation rates, respectively. 
	
	For any mode-wise contribution $X(\bm k)$, we define its cumulative counterpart, 
	$X^{<}(\kappa)$, by summing over all shells below the cutoff wavenumber $\kappa$.
	The cumulative advective flux $\Pi_f:=-T_f^<(\kappa)$ is defined such that 
	positive values indicate a net transfer of kinetic energy towards smaller scales. 
	In a statistically stationary state, the cumulative kinetic-energy budget reads
	\begin{equation}
		I_A^<(\kappa)
		=\Pi_f(\kappa)+T_Q^<(\kappa)+D_\nu^<(\kappa)+D^<_\mu(\kappa).
	\end{equation}
	Figure~\ref{fig:spectra}(b) shows the cumulative energy-budget contributions 
	as functions of the dimensionless wavenumber. All quantities are normalised by
	the total injected power $\varepsilon_{\rm act}=I_A^{<}(\infty)$.
	Figure~\ref{fig:spectra}(b) shows a negative 
	energy flux, consistent with what has been reported in earlier studies, 
	albeit at relatively low Reynolds numbers~\cite{Koch2021}. Note that, 
	the regime with negative $\Pi_f$ coincides with the range of scales over 
	which the kinetic energy spectrum exhibits a $k^{-5/2}$ scaling. The inset of Fig.~\ref{fig:spectra}(b) highlights a close correspondence between the crossover 
	wavenumber $k_\times$, that marks the transition of the spectrum from $k^{-5/2}$ 
	to $k^{-4}$, and the wavenumber \(k'_\times\), at which the negative energy flux 
	vanishes. However, unlike in two-dimensional Navier–Stokes turbulence, $\Pi_f$ 
	is not constant across the range of wavenumbers. Thus, although there is a presence of 
	negative energy flux, we do not observe a conventional inverse energy cascade. 
	This is further supported by visual inspection of the temporal vorticity evolution 
	(refer to the supplement files).
	
	The cumulative energy budget tell us the net transfer of kinetic energy across a 
	given wavenumber, but it does not reveal which scales are involved in these 
	interactions. In particular, it does not distinguish the source and receiving 
	scales of the advective transfer, nor does it identify the nematic and velocity 
	scales involved in the energy exchange mediated by passive stress. 
	To have a detailed picture of these scale-to-scale interactions, we further 
	decompose cumulative contributions     into shell-to-shell transfers.

	Let, $I$ and $J$ denote shell indices, referring to the source and receiving 
	velocity shells for advective transfer, and to the nematic and velocity shells, 
	respectively, for passive-stress transfer. We now project eq.~\eqref{eq:u} onto 
	velocity shell $J$ to obtain,
	\begin{equation}
		\frac{\mathrm d E_J}{\mathrm dt}=\sum_I(T^f_{IJ}-T^Q_{IJ})+I_A^{(J)}-D_\nu^{(J)}-D_\mu^{(J)}.
	\end{equation}
	Here, $E_J$ denotes the kinetic energy contained in velocity shell $J$; 
	$I_A^{(J)}$, $D_\nu^{(J)}$, and $D_\mu^{(J)}$ denote 
	the active energy injection, viscous dissipation, and frictional dissipation, 
	respectively, in velocity shell $J$.
	The term $T^f_{IJ}$ denotes the advective transfer of kinetic energy from 
	velocity shell $I$ to velocity shell $J$. Positive values indicate a gain 
	of kinetic energy in shell $J$. In contrast, $T^Q_{IJ}$ quantifies the energy 
	exchange between velocity shell $J$ and the nematic field through the 
	contribution of the passive stress attributed to nematic shell $I$. 
	Positive values correspond to a loss of kinetic energy from the fluid to the 
	nematic field. By construction, the cumulative contributions $\Pi_f$ and $T_Q^<$ 
	can be expressed in terms of the shell-to-shell transfers as
	\begin{equation}
		\Pi_f(\kappa)=\sum_{I\leq \kappa<J}T^f_{IJ},
		\qquad
		T_Q^<(\kappa)=\sum_{J\leq \kappa}\sum_I T^Q_{IJ}.
	\end{equation}
	For details of the derivation carried out 
	in this section we refer the reader to the Supplemental Material~\cite{SM}. 
	
	Figure~\ref{fig:budget}(a) shows the normalised shell-to-shell advective transfer
	$T^f_{IJ}/\varepsilon_{\rm act}$ as a function of the source and receiving 
	wavenumbers, both scaled by $\ell_\alpha=\sqrt{K/\alpha}$. The transfer shows the 
	expected antisymmetry and is predominantly concentrated near the diagonal, indicating 
	local interactions between velocity modes. However, significant off-diagonal 
	contributions are also observed, particularly at $k\ell_\alpha\ll1$, corresponding 
	to the range that exhibit the $k^{-5/2}$ kinetic energy spectrum. A qualitatively
	similar transfer profile has been reported for the TTSH model, that contains 
	the same Navier–Stokes nonlinearity~\cite{BratanovPNAS2015}.
	
	\begin{figure}[t]
		\centering
		\includegraphics[width=\linewidth]{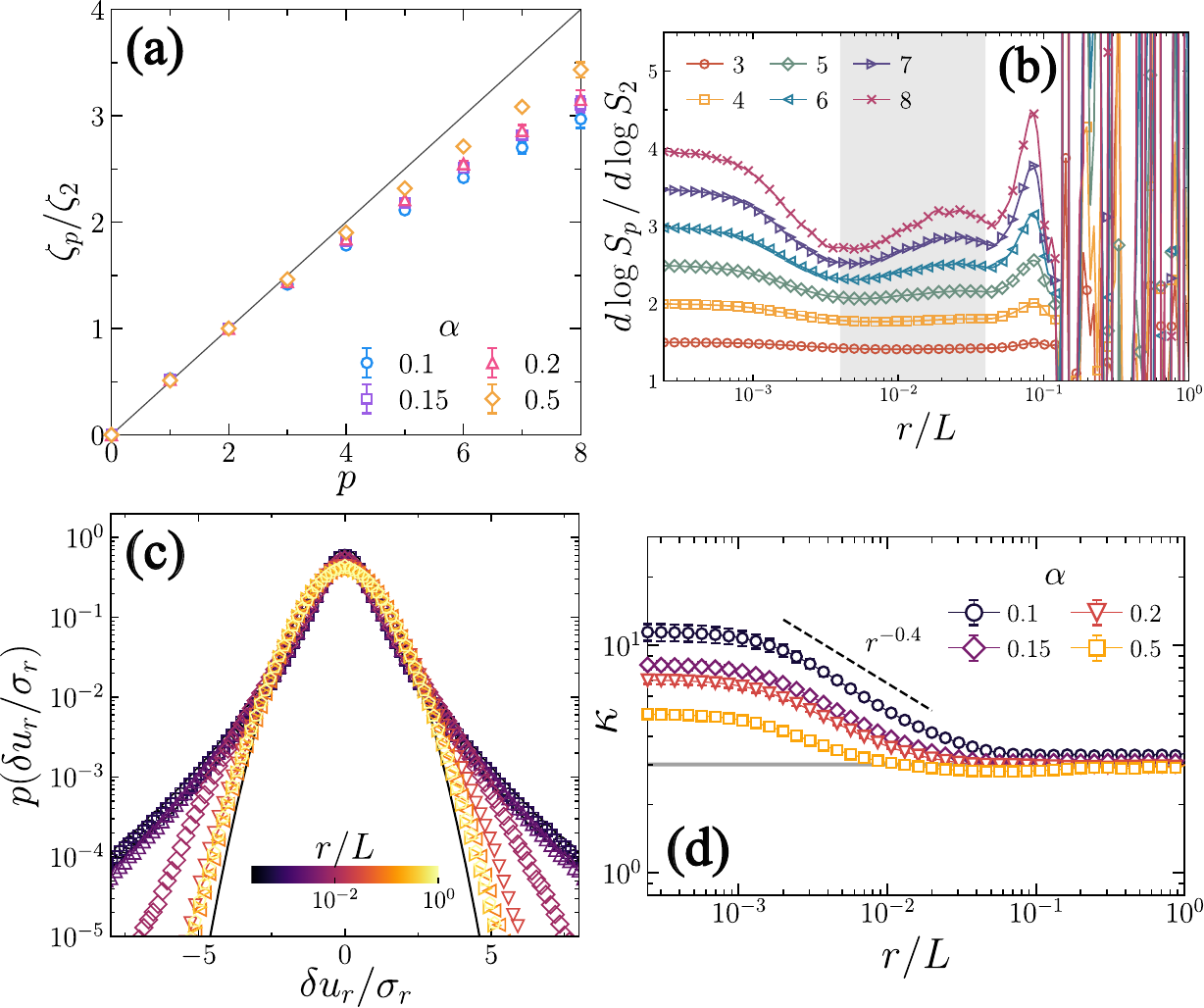}
		\caption{
			Eulerian first-difference statistics for inertial active nematics in IDC phase. 
			(a) Equal-time velocity scaling exponents obtained using ESS for different $\alpha$ (see legend). Solid line denotes the non-intermittent, monofractal prediction.
			(b) Local slope of equal-time velocity 
			structure functions (under ESS assumption) as a function
			of dimensionless separation $r/L$. The shaded region depicts fitting regime. 
			(c) Probability distribution function (p.d.f.) of normalised (by their individual standard deviation) velocity increments corresponding to different dimensionless separation $r/L$ (colors in log scale). Solid curve denotes Gaussian distribution.
			(d) Kurtosis of first difference increments as a function of dimensionless separation $r/L$ for different $\alpha$ (see legend). Solid horizontal line denote $\kappa=3$ which is the
			Gaussian prediction. Panel (b) and (c) are shown for $\alpha=0.1$.
		}
		\label{fig:8}
	\end{figure}

	Unlike the advective transfer, the passive-stress coupling $T^Q_{IJ}$ has 
	no antisymmetry and hence non-conserving. 
	Figure~\ref{fig:budget}(b) reveals a scale-dependent exchange, 
	with predominantly positive contributions at low receiving wavenumbers, that indicate 
	a transfer of kinetic energy from the flow to the nematic field. 
	At larger receiving wavenumbers, negative contributions become significant, 
	particularly for low nematic wavenumbers, indicating a return of energy from the 
	nematic field to the flow through nonlocal coupling. This picture is also 
	reflected in the cumulative exchange $T_Q^<(\kappa)$, 
	which first increases and subsequently decreases, while remaining positive over the 
	entire range. Thus, passive nematic stress remove kinetic energy from the flow 
	at large scales but return some of it at smaller scales.
	
	These results reveal a scale-dependent competition between local and 
	nonlocal advective transfers and the energy exchange between the velocity and 
	nematic fields. We next investigate whether these underlying nonlinear and nonlocal 
	transfers manifest themselves in the emergence of intermittency.

	\subsection{Intermittency}
	
	We first investigate intermittency in the Eulerian framework by examining 
	the scaling exponents, $\zeta_p$, obtained from the $p$-th order equal-time
	velocity structure function. We focus on the range of scales over which 
	the kinetic energy spectrum exhibits a $k^{-5/2}$ scaling. Through the 
	Wiener–Khinchin theorem, this spectral scaling predicts $\zeta_2=3/2$, 
	that is in agreement with our numerical results (refer to Fig.~\ref{fig:S5} 
	in additional figures in~\cite{SM}).
	The higher-order exponents are 
	extracted using the ESS method, as discussed above.

	Figure~\ref{fig:8}(a) shows the resulting scaling exponents, that shows 
	a systematic departure from the non-intermittent (monofractal) prediction. 
	This departure is further evident in the local slopes shown in 
	Fig.~\ref{fig:8}(b), where clear plateaus emerge away from the monofractal 
	predictions. The statistics of velocity increments provide further evidence 
	of intermittency---their probability distributions exhibit fat 
	tails at small scales, while the kurtosis significantly exceeds the Gaussian 
	value. Moreover, the kurtosis follows a power-law scaling, $\kappa(r)\sim r^{-\beta}$, 
	with $\beta\simeq 0.4$, as shown in Fig.~\ref{fig:8}(c,d).
	
\begin{figure}[t]
		\centering
		\includegraphics[width=\linewidth]{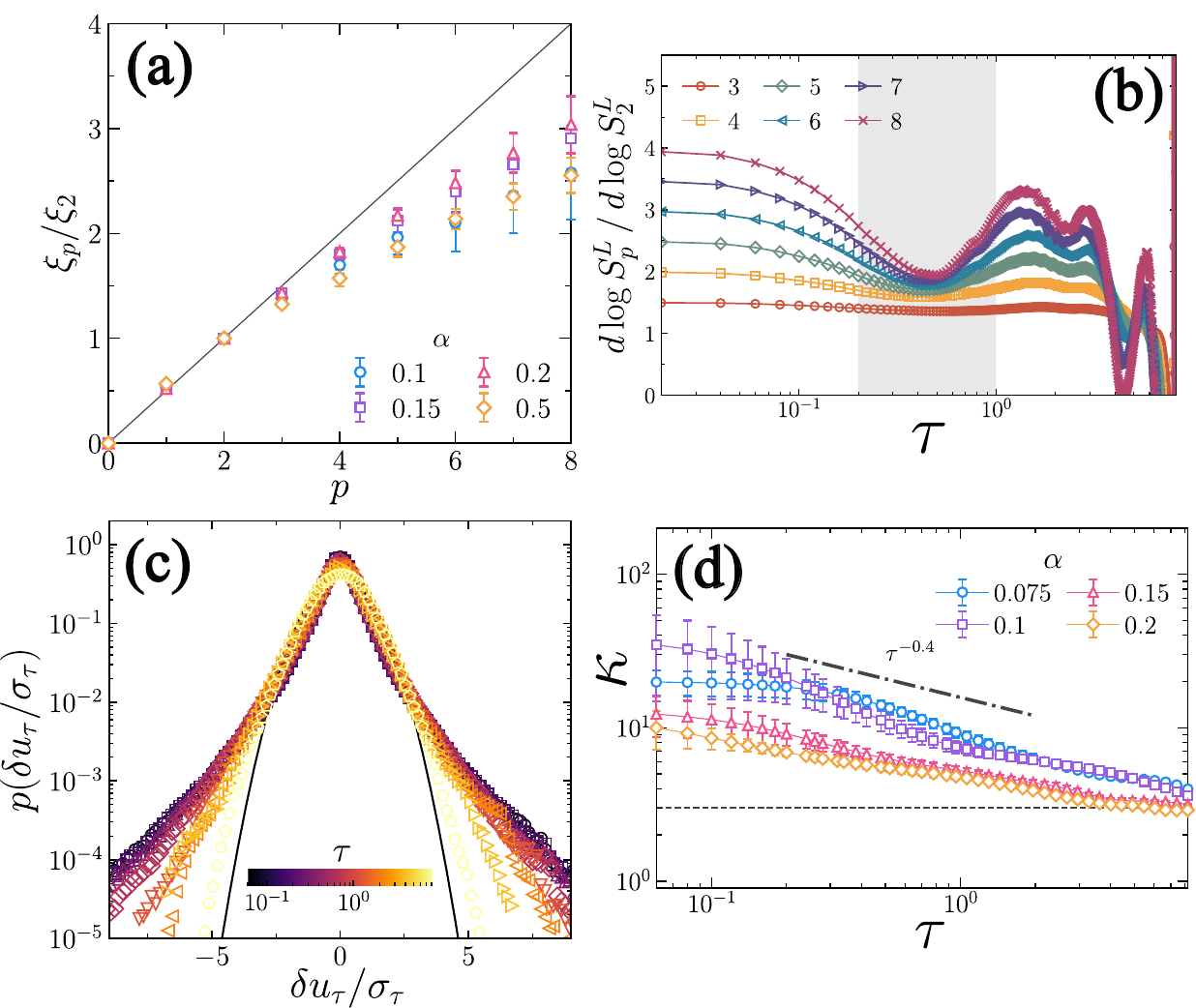}
		\caption{
		Lagrangian first-difference statistics for inertial active nematics in IDC phase. 
		(a) Lagrangian velocity scaling exponents obtained using ESS for different $\alpha$ (see legend). Solid line denotes the non-intermittent, monofractal prediction.
		(b) Local slope of Lagrangian velocity 
		structure functions (under ESS assumption) as a function
		of time lag $\tau$. The shaded region depicts fitting regime. 
		(c) Probability distribution function (p.d.f.) of normalised (by their individual standard deviation) Lagrangian velocity increments corresponding to different time lag $\tau$ (colors in log scale). Solid curve denotes Gaussian distribution.
		(d) Kurtosis of first difference Lagrangian velocity increments as a function of time lag $\tau$ for different $\alpha$ (see legend). Solid horizontal line denote $\kappa=3$ which is the
		Gaussian prediction. Panel (b) and (c) are shown for $\alpha=0.1$.
		}
		\label{fig:9}
	\end{figure}

	After we obtain intermittency in the first-order differences of the 
	Eulerian velocity increments, we next investigate its manifestation in the 
	Lagrangian framework. Figure~\ref{fig:9}(a) shows the Lagrangian scaling exponents 
	extracted using the ESS procedure, revealing clear evidence of multiscaling. 
	This is further supported by the local slopes of the Lagrangian structure 
	functions in Fig.~\ref{fig:9}(b). The Lagrangian velocity increments also show 
	non-Gaussian statistics, as evidenced by 
	their fat tails (see Fig.~\ref{fig:9}(c)) and the deviation of the kurtosis from 
	its Gaussian value. However, the kurtosis shows no clear power-law dependence 
	on $\tau$ (refer to Fig.~\ref{fig:9}(d)), where a reference scaling of $\tau^{-0.4}$ 
	is plotted as a guide to the eye.
	
	The kinetic energy spectrum $E(k)\sim k^{-5/2}$ implies a characteristic 
	spatial H\"older exponent $h\simeq 3/4<1$. This allows us to employ the 
	multifractal formalism to establish a bridge between the Eulerian and 
	Lagrangian scaling exponents~\cite{multifractal1,multifractal2,multifractal3,multifractal4,multifractal5}. 
	The resulting predictions successfully capture the anomalous scaling of the Lagrangian structure 
	functions and therefore confirms the presence of intermittency in both descriptions.
	
	These results demonstrate that intermittency in inertial active 
	nematics manifests consistently in both Eulerian and Lagrangian descriptions, 
	already at the level of first-order velocity increments.
	
	\section{Dissipation statistics}
	\begin{figure*}[t]
		\centering
		\includegraphics[width=\linewidth]{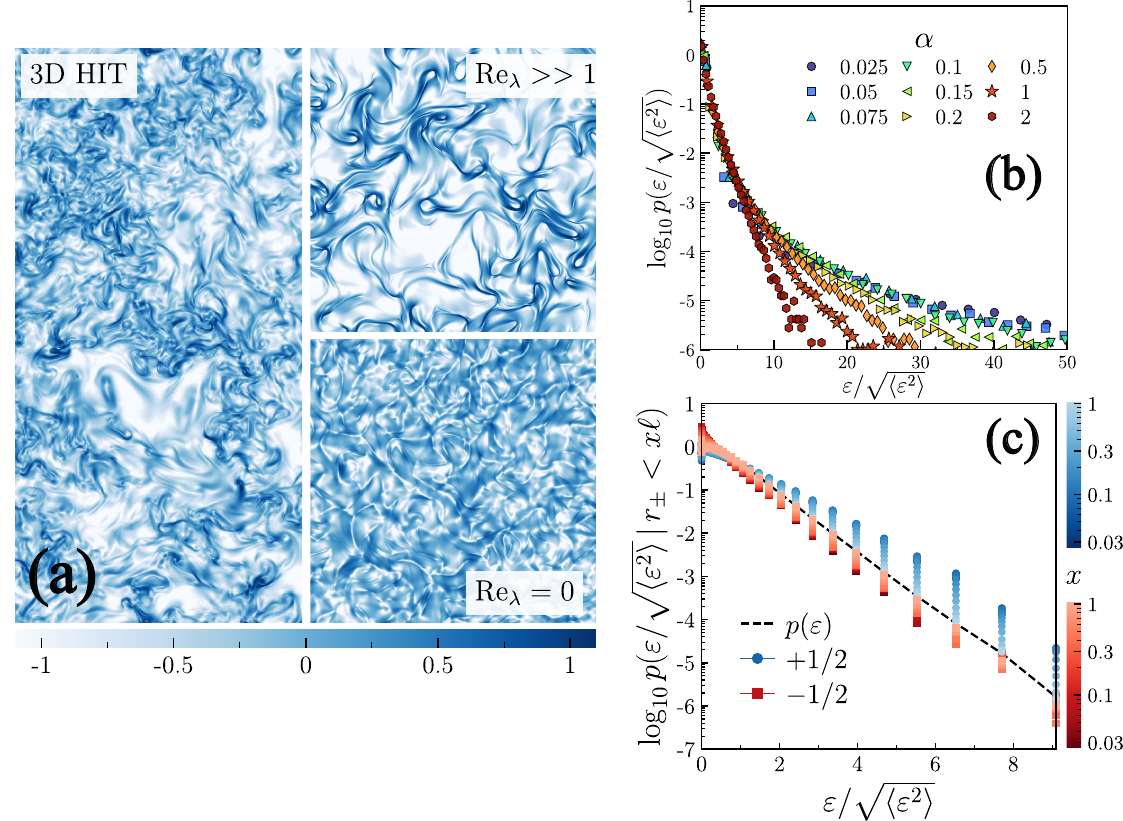}
		\caption{Dissipation statistics in active nematics, with and without inertia.
			(a) Pseudo-color plots of the normalised (by its rms value) dissipation field $\varepsilon$
			(defined in the main text; logarithmic color scale). Left: a 2D slice of the
			dissipation field in 3D homogeneous isotropic turbulence (3D HIT) from DNS.
			Top right: inertial active nematics in the IDC phase at $\alpha=0.2$.
			Bottom right: active nematics in the Stokes limit at
			$(\alpha,K)=(1.5,0.01)$.
			(b) P.d.f.s of $\varepsilon/\sqrt{\langle\varepsilon^2\rangle}$ for
			different $\alpha$ (see legend) in inertial active nematics.
			(c) Conditional p.d.f.s of $\varepsilon/\sqrt{\langle\varepsilon^2\rangle}$,
			sampled within a disc of radius $R=x\ell_d$, (see colorbar for $x$) 
			around $+1/2$ and $-1/2$ defects (see legend) and overall $p(\varepsilon)$, 
			in the Stokes limit at $(\alpha,K)=(1.5,0.01)$.}
		\label{fig:10}
	\end{figure*}
	
	In three-dimensional fluid turbulence, intermittency is not only confined to
	velocity increments, but also, identifiable in the dissipation field 
	$\varepsilon(\mathbf{x},t)=2\nu E_{ij}E_{ij}$ statistics.
	This follows from the Kolmogorov's refined similarity 
	hypothesis~\cite{Kolmogorov1962} that shows 
	anomalous scaling of $S_p(r)$ and multifractal
	fluctuations of $\varepsilon$ are two sides of the same 
	coin~\cite{frisch1995,MeneveauSreenivasan1991,SreenivasanKailasnath1993}.
	Dissipation is well known to have intermittent bursts, concentrated on
	highly localized thin structures~\cite{intermittency,Sreeni},
	and its probability density function has heavy,
	stretched-exponential tails confirmed in both DNSs 
	and experiments~\cite{Yeung2012,Schumacher2014}. 
	As a result, rare, extreme events---where velocity gradients and 
	dissipation exceed their means by orders of magnitude---contribute 
	substantially to the overall statistics and become more extreme with increasing
	Reynolds number~\cite{Yeung2012,Buaria2019,Ishihara2009}. Thus it 
	offers a sensitive probe of
	intermittency. Therefore, the next natural question in the context of active nematics would be--
	whether the intermittent velocity fluctuations reported above are accompanied
	by an intermittent dissipation field, and, if so, where in the flow
	the extreme events are located.
	
	Figure~\ref{fig:10}(a) shows pseudo-color plots of the normalised dissipation
	field, on a logarithmic color scale, for inertial active nematics
	(top right) and for the Stokes limit (bottom right). Both are compared with a
	2D slice of the dissipation field from DNS of
	3D homogeneous isotropic turbulence (3D HIT, left).
	In 3D HIT, intense dissipation is concentrated in 
	sheet- and filament-like structures that cluster into patches, separated by
	large quiescent regions of weak dissipation. The inertial active nematic
	shows a qualitatively similar picture where dissipation is
	localized on curved filaments with sharp hook-like
	ends, while a substantial fraction of the domain remains nearly
	quiescent. In contrast, the Stokes limit shows a much more homogeneous,
	space-filling pattern of finely spaced structures, with
	weaker contrast between active and quiescent regions.
	This visual impression is consistent with the Eulerian statistics
	above---strong clustering of dissipation yields intermittency in the
	inertial case, whereas the Stokes limit is weakly intermittent (as it is
	observed only in the second difference of the velocity increments). 
	
	Figure~\ref{fig:10}(b) shows the p.d.f.s of the normalised dissipation field, 
	for different $\alpha$ values
	for inertial active nematics. For all $\alpha$, the
	distributions are strongly non-Gaussian and stretched tails
	signal rare but intense dissipation events. For different $\alpha$,
	the profile of p.d.f.s indicates the extreme
	dissipation events become more probable as the activity is decreased. 
	This phenomena is also reflected in the Eulerian scaling exponents that 
	show stronger deviation from the monofractal prediction as when $\alpha$
	is smaller. In the Stokes limit, similar qualitative trend is observed.
	
	To locate the extreme dissipation events, we sample the
	dissipation field in the neighbourhood of the topological defects. 
	We first determine the characteristic defect spacing, 
	$\ell_d=L/\sqrt{\langle N_d\rangle}$, 
	where $N_d$ denotes the total number of defects. Next, we sample the local 
	dissipation field within discs of radius $R=x\ell_d$ 
	centred at individual defects where $0.03\lesssim x\lesssim1$.
	Figure~\ref{fig:10}(c) shows the resulting conditional p.d.f.s of
	$\varepsilon/\sqrt{\langle\varepsilon^2\rangle}$ in the Stokes limit case. 
	Near the $-1/2$ defects, the p.d.f. decays more rapidly as we look closer
	to the defect (i.e., small $x$), whereas near 
	the $+1/2$ defects, it exhibits a heavier tail which tells us that 
	large dissipation events substantially more probable.
	Thus, intense dissipation events are preferentially
	localised near the $+1/2$ defects. This may correspond to the
	self-propulsion of $+1/2$ defects, which generate strong local
	flows and velocity gradients, whereas $-1/2$ defects are non-motile and
	produce weaker flows. Similar qualitative behavior is observed
	for the inertial active nematics.

	\section{Conclusion}
	
	We have used direct numerical simulations of the active
	nemato-hydrodynamic equations to ask whether active nematic turbulence is
	intermittent, both in the cascade-free Stokes limit and when inertia (and
	substrate friction) is (are) restored. In the Stokes limit, upon recovering the
	known $k^{-1}$ and $k^{-4}$ scalings kinetic energy spectra~\cite{AlertNatPhys2020,giomi},
	we find that the first-order Eulerian velocity increments are Gaussian and
	monofractal. Intermittency appears only in the second-order differences,
	which isolate the sub-leading contribution to a smooth velocity field, exactly
	as in smooth elastic turbulence~\cite{Rosti2024}. In contrast, the Lagrangian
	statistics show no intermittency at either order.
	
	With inertia and friction at $Re_\lambda\simeq200$, the flow organises into
	three dynamical states, which we call inertial dilute-defect, defect-chaos, and
	vortex-condensate phases. They differ both qualitatively and in their kinetic
	energy spectra; $k^{-3}$ in the dilute-defect phase, and a crossover from
	$k^{-5/2}$ to $k^{-4}$ in the other two. The latter differs from the Kolmogorov-like
	spectrum reported for frictionless condensates~\cite{Saghatchi2022}, which
	points to a possible new universality class of inertial active turbulence.
	In the defect-chaos phase, the energy flux is negative over the range of
	scales where $k^{-5/2}$ is observed, consistent with earlier work at lower
	Reynolds numbers~\cite{Koch2021}, yet it is not constant, so there is no
	conventional inverse cascade. The shell-to-shell analysis further resolves,
	how energy is exchanged nonlocally between the
	velocity and nematic fields through the passive stress. In IDC phase, where
	defects and inertia interact, intermittency is seen to be present in the
	first-order differences and in both the Eulerian and the Lagrangian descriptions.
	Finally, the dissipation field is strongly non-Gaussian, extreme dissipation
	events become more probable as the activity decreases, and these events are
	localised near the self-propelled $+1/2$ defects.
	
	These findings have several implications and open new directions
	for future work. First, intermittency is present in the Stokes limit even
	though there is no hydrodynamic cascade~\cite{AlertNatPhys2020,Carenza2020}.
	This is a complimentary route to intermittency, different from the energy cascade of
	three-dimensional turbulence~\cite{frisch1995,Kolmogorov1962} and from the
	self-advection of polar active fluids~\cite{KiranPRL2025}.
	It also shows that neither the absence of transfer across scales nor a smooth
	velocity field rules out intermittency~\cite{Boffetta2012}. A clear understanding of how
	this intermittency is generated, and how the
	extreme dissipation events near $+1/2$ defects depend on activity also
	remains open. In the Stokes limit, at very low defect density, the flow around an isolated
	defect can be determined in an asymptotic limit~\cite{inprep}. The solution produce singular
	vorticity gradients only near $+1/2$ defects, which give rise to
	intermittency with a bifractal profile of exponents, similar to that produced by
	shocks in the Burgers equation~\cite{BecKhanin2007,FrischBec2001}.
	
	A parallel possible direction for future work would be to perform a multifractal 
	analysis of the dissipation field to obtain the generalised H\"older dimension 
	and thereby obtain the Eulerian and Lagrangian
	(from bridge relations) scaling exponents. 
	
	Second, the Eulerian second-difference statistics are intermittent, but the
	Lagrangian ones are Gaussian. This suggests a broken link between space and
	time, as reported for elastic turbulence~\cite{FoggiRota2025,Garg2021}.
	To the best of our knowledge, there are no bridge relations between Eulerian and
	Lagrangian exponents for second differences in smooth flows. So it remains
	open whether the link is broken here, and if so, how and why. 
	Lagrangian tracking in
	experiments on microtubule--motor and cellular
	systems~\cite{Sanchez2012,Pearce2026} could test our results that
	Lagrangian statistics are Gaussian in the Stokes limit and multifractal in the
	inertial regime. 
	
	Third, the $k^{-5/2}$ (IDC and IVC phases) and $k^{-3}$ (IDD phase) spectra
	have so far been identified only numerically and therefore a theoretical derivation of
	these exponents remains open. Each of the three inertial states, which show
	distinct spectra and statistics, deserves a dedicated study of its own. Furthermore, 
	a theoretical understanding of the conditions for the transitions
	between the different dynamical states remains to be explored.

	Our results demonstrate that intermittency in complex flows
	can also arise in absence of a conventional cascade---through topological defects.
	Active nematics, thus serves as an example where fluctuations in living/driven matter
	can be extreme for reasons that classical turbulence does not anticipate.

	\begin{acknowledgements}
		The authors would like to thank Siddhartha Mukherjee and
		Samriddhi Sankar Ray for their valuable comments on the manuscript.
		BP acknowledges Wissenschaftliches Begegnungszentrum, Göttingen for
		hospitality during his stay at MPI-DS. BP also thanks Aikya Banerjee
		and Arindam Kundagrami for insightful discussions.
		AK acknowledges the support of the Department of Atomic Energy, 
		Government of India, under project no. RTI4019 and thanks Kunal Kumar for valuable disccusions.
		The authors thank Anthropic Claude (Sonnet 5.5) for helping identify a 
		bug in preliminary DNS code.
	\end{acknowledgements}

	\textit{Note added}--During the preparation of this manuscript, the authors 
	became aware of a related ongoing work on intermittency in active nematic turbulence, 
	combining experiments, simulations, and theory, conducted independently and in 
	parallel by M. Hillebrand, L. Puggioni, M. Vergés-Vilarrubia, O. Bantysh, F. Sagués, 
	J. Ignés-Mullol, L. Giomi, and R. Alert, which is currently being prepared for publication.
	
	\bibliography{reference}


	\clearpage
	\onecolumngrid
	\setcounter{section}{0}
	\setcounter{equation}{0}
	\setcounter{figure}{0}
	\setcounter{table}{0}
	\renewcommand{\thesection}{S\arabic{section}}
	\renewcommand{\thesubsection}{S\arabic{section}.\arabic{subsection}}
	\renewcommand{\theequation}{S\arabic{equation}}
	\renewcommand{\thefigure}{S\arabic{figure}}
	\renewcommand{\thetable}{S\arabic{table}}
	\renewcommand{\theHsection}{S\arabic{section}}
	\renewcommand{\theHequation}{S\arabic{equation}}
	\renewcommand{\theHfigure}{S\arabic{figure}}
	\renewcommand{\theHtable}{S\arabic{table}}
	
	\begin{center}
		{\large\bfseries Supplement Material for\\
			``Signatures of intermittency in active nematic turbulence''}\\[6pt]
		Bikram Pal and Anikat Kankaria
	\end{center}

	\section{Direct Numerical Simulations}
	We perform direct numerical simulations (DNSs) of the 2D incompressible 
	active nemato-hydrodynamic equations using pseudospectral
	method. All simulations were carried out in a 2D periodic domain with 
	$N^2=4096^2$ collocation points.
	To avoid aliasing errors, we retain only Fourier modes with 
	wavenumbers up to $N/6$ in each direction. 
	The governing equations are given in the main text.
	Broadly the simulations can be classified in two category--Stokes case and
	inertial case. In the following we report our simulation parameters for both
	cases.
	
	\begin{itemize}
		\item For the Stokes case we use $L=12\pi$, $\rho=1$, $A=-0.3$, $B=0$, $C=0.3$, $\Gamma=0.34$, $\mu=0$, $\xi=0$, $\nu=0.1$. Activity $\alpha$ and Elastic constant $K$ are mentioned in the main text.
		\item For the inertial case we use $L=10\pi$, $\rho=1$, $A=-0.3$, $B=0$, $C=0.3$, $\Gamma=0.34$, $\mu=0.05$, $\xi=1$, $\nu=0.005$, $K=0.005$. Activity $\alpha$ is mentioned in the main text.
	\end{itemize}
	
	The equations are integrated in time using a fourth-order Runge--Kutta
	(RK4) scheme with time step $0.0001\leq\Delta t\leq0.002$. 
	Each simulation was evolved for a sufficiently
	long time to reach a statistically stationary non-equilibrium steady state
	(NESS), from which all quantities reported in the main text are measured.
	For Lagrangian statistics, we seeded $2^{20}$ tracer particles in the flow and
	tracked their position and velocity in the flow.

	\section{Spectral kinetic energy budget}
	\label{sec:fourier}
	
	For a real field $f$, we write its Fourier transform as
	\begin{equation}
		f(\bm r)=L^{-1}\sum_{\bm k}\hat f(\bm k)e^{i\bm k\cdot\bm r},
	\end{equation}
	where the Fourier coefficient is
	\begin{equation}
		\hat f(\bm k)=L^{-1}\int f(\bm r)e^{-i\bm k\cdot\bm r}.
	\end{equation}
	Since $f$ is real, $\hat f(-\bm k)=\hat f^*(\bm k)$.
	Also recall the Parseval's identity,
	\begin{equation}
		\int fg
		=\sum_{\bm k}\mathrm{Re}\left[
		\hat f(\bm k)\hat g^*(\bm k)\right].
	\end{equation}
	The Navier-Stokes equation with all the stress contributions is given as
	\begin{equation}
		\rho(\partial_tu_i+u_k\partial_ku_i)=\partial_j\Pi_{ij}-\mu u_i,
		\label{eq:NS}
	\end{equation}
	where $\Pi_{ij}=-P\delta_{ij} + 2\eta E_{ij}-\alpha Q_{ij}+\Pi_{ij}^{\rm pass}$.
	We refer the reader to the main text for details of each term.
	Now we take the Fourier transform of Eq.~\eqref{eq:NS}, multiply
	by $\hat u_i^*(\bm k)$ and take the real part, to obtain
	the mode-wise kinetic-energy budget
	\begin{equation}
		\partial_t E(\bm k)
		=T_f(\bm k)-T_Q(\bm k)
		+I_A(\bm k)-D_\nu(\bm k)-D_\mu(\bm k),
		\label{eq:specbud1}
	\end{equation}
	where
	\begin{align}
		E(\bm k) &= \frac{\rho}{2}|\hat{\bm u}|^2, &
		T_f(\bm k) &= -\rho\operatorname{Re}\!\big[\hat u_i^*\,\widehat{u_j\partial_j u_i}\big],\\
		T_Q(\bm k) &= -\operatorname{Re}\!\big[i k_j\hat\Pi^{\rm pass}_{ij}\hat u_i^*\big], &
		I_A(\bm k) &= -\alpha\operatorname{Re}\!\big[i k_j\hat Q_{ij}\hat u_i^*\big],\\
		D_\nu(\bm k) &= \eta k^2|\hat{\bm u}|^2, &
		D_\mu(\bm k) &= \mu|\hat{\bm u}|^2.
	\end{align}
	Here, $T_f(\bm k)$ is the nonlinear advective contribution,
	$T_Q(\bm k)$ is the contribution from passive nematic stresses,
	$I_A(\bm k)$ is the active energy injection, and
	$D_\nu(\bm k)$ and $D_\mu(\bm k)$ are the viscous and
	frictional dissipation, respectively. 
	
	We next introduce shell-summed quantities. For any
	mode-wise quantity $X(\bm k)$, its radial shell sum is defined as
	\begin{equation}
		\mathcal X(k)\equiv\sum_{k-\frac12<|\bm k'|\leq k+\frac12}X(\bm k').
		\label{eq:shellsum}
	\end{equation}
	Thus, calligraphic symbols denote shell-summed spectra, whereas
	the corresponding non-calligraphic symbols refer to individual
	Fourier modes. We define the cumulative quantities up to a
	cutoff wavenumber $\kappa$ by
	\begin{equation}
		\Pi_f(\kappa)=-\!\sum_{k\leq\kappa}\mathcal T_f(k),\quad
		T_Q^{<}(\kappa)=\sum_{k\leq\kappa}\mathcal T_Q(k),\quad
		I_A^{<}(\kappa)=\sum_{k\leq\kappa}\mathcal I_A(k),\quad
		D_\nu^{<}(\kappa)=\sum_{k\leq\kappa}\mathcal D_\nu(k),\quad
		D_\mu^{<}(\kappa)=\sum_{k\leq\kappa}\mathcal D_\mu(k).
	\end{equation}
	The sign convention for $\Pi_f$ is such that
	$\Pi_f(\kappa)>0$ denotes a net transfer of kinetic energy
	from modes with $k<\kappa$ to modes with $k>\kappa$.
	Also we have, $\Pi_f(0)=\Pi_f(\infty)=0$. In a statistically stationary state, 
	summing
	Eq.~\eqref{eq:specbud1} over all modes below $\kappa$ gives
	\begin{equation}
		I_A^{<}(\kappa)
		=\Pi_f(\kappa)+T_Q^{<}(\kappa)+D_\nu^{<}(\kappa)+D_\mu^{<}(\kappa).
		\label{eq:cum}
	\end{equation}

	\section{Shell-to-shell decomposition}
	\label{sec:shell}
	
	The cumulative fluxes of Sec.~\ref{sec:fourier} give the net transfer across a
	cutoff wavenumber $\kappa$, but they do not tell \emph{which} scales exchange
	energy with one another. To answer this, we resolve every transfer term into
	contributions labelled by a pair of shells $(I,J)$.
	
	For a periodic box, the wave vectors are $\bm k=k_0\bm n$ with
	$k_0=2\pi/L$ and $\bm n\in\mathbb Z^2$. We partition Fourier space into
	circular shells of unit width $k_0$, $S_n=\{\bm k:\; n\le |\bm k|/k_0<n+1\}$,
	with $n=0,1,2,\ldots,$ and define the projection of a field $f$ onto shell $n$ as
	\begin{equation}
		f^{(n)}(\bm r)\equiv(P_nf)(\bm r)=L^{-1}\sum_{\bm k\in S_n}\hat f(\bm k)\,e^{i\bm k\cdot\bm r}.
	\end{equation}
	Shell labels are denoted by $I$ and $J$. Shell $n=0$ contains only the mean
	mode $\bm k=\bm 0$. The projectors have three properties that we will use later--
	(i) $f=\sum_n f^{(n)}$, (ii) $P_n$ commutes with $\partial_t$ and $\partial_j$ and 
	(iii) Fields in different shells are orthogonal,
	$\int f^{(I)}g^{(J)}=\delta_{IJ}\int f^{(I)}g^{(I)}$, so that
	$\int f\,g^{(J)}=\int f^{(J)}g^{(J)}$.
	
	We now apply $P_J$ to Eq.~\eqref{eq:NS}, then multiply by $u_i^{(J)}$ and
	integrate over the domain to obtain
	\begin{equation}
		\frac{\mathrm{d} E_J}{\mathrm{d} t}
		=\sum_I\left(T^f_{IJ}-T^Q_{IJ}\right)
		+I_A^{(J)}-D_\nu^{(J)}-D_\mu^{(J)},
		\label{eq:shellkin}
	\end{equation}
	where,
	\begin{align}
		E_J &=\frac{\rho}{2}\sum_{\bm k\in S_J}|\hat{\bm u}|^2
		&
		T^f_{IJ} &= -\rho\sum_{\bm k\in S_J}\mathrm{Re}\!\left[\hat u_i^{*}(\bm k)\,
		\widehat{\big(u_k\partial_k u_i^{(I)}\big)}(\bm k)\right],
		\label{eq:Tf}\\[6pt]
		T^Q_{IJ} &= -\sum_{\bm k\in S_J}\mathrm{Re}\!\left[ik_j\,\hat\Pi^{\rm pass}_{(I)ij}(\bm k)\,\hat u_i^{*}(\bm k)\right],
		\label{eq:TQshell}
		&
		I_A^{(J)} &= \alpha\sum_{\bm k\in S_J}\mathrm{Re}\!\left[\hat Q_{ij}\hat E_{ij}^{*}\right],\\[6pt]
		D_\nu^{(J)} &= \eta\sum_{\bm k\in S_J}k^2|\hat{\bm u}|^2,
		&
		D_\mu^{(J)}&=\mu\sum_{\bm k\in S_J}|\hat{\bm u}|^2.
	\end{align}
	The pressure term drops out due to incompressibility condition $\partial_iu_i^{(J)}=0$.
	Here  $T^f_{IJ}$ is the rate at which advection \emph{moves kinetic energy
		from velocity shell $I$ to velocity shell $J$}. It is well known that advective transfer is antisymmetric, $T^f_{IJ}=-T^f_{JI}$
	with $\sum_{I,J}T^f_{IJ}=0$, that follows from
	$$\int u_k\partial_k(u_i^{(I)}u_i^{(J)})=0$$ for incompressible flows. Hence,
	advection only redistributes kinetic energy. 
	
	On the other hand,
	$T^Q_{IJ}$ is the rate at which velocity shell $J$ \emph{loses}
	kinetic energy to the nematic field through passive stress contributions
	that is attributed to nematic shell $I$. The passive transfer has no such symmetry
	and therefore is non-trivial transfer.
	
	A sum of Eq.~\eqref{eq:shellkin} over $J\le c$ and averaging in the stationary state gives the
	cumulative budget
	\begin{equation}
		I_A^{<}(\kappa_c)=\Pi_f(\kappa_c)+T_Q^{<}(\kappa_c)+D_\nu^{<}(\kappa_c)+D_\mu^{<}(\kappa_c),
		\label{eq:shellcum}
	\end{equation}
	with $\Pi_f(\kappa_c)=\sum_{I\le c<J}T^f_{IJ}=-\sum_{J\le c}\sum_IT^f_{IJ}$ and
	$T_Q^{<}(\kappa_c)=\sum_{J\le c}\sum_IT^Q_{IJ}$. This is Eq.~\eqref{eq:cum}
	written in terms of shell-to-shell transfers.

	\subsection*{Remark on $T_{IJ}^Q$}
	
	If we sum the shell budget over $I$, we must obtain the total exchange between
	velocity shell $J$ and the nematic field,
	\begin{equation}
		T^Q_J=\int\Pi^{\rm pass}_{ij}\,\partial_ju_i^{(J)}
		=-\sum_{\bm k\in S_J}\mathrm{Re}\!\left[ik_j\,\hat\Pi^{\rm pass}_{ij}(\bm k)\,\hat u_i^{*}(\bm k)\right].
		\label{eq:TQJ}
	\end{equation}
	The advective transfer was bilinear in the velocity, and therefore 
	labelling it by the shell of the advected field $u^{(I)}$ is immediate. 
	However, the passive stress is
	complicated as it is a nonlinear function of $Q$ and $\nabla Q$; and a product of
	modes from several nematic shells can contribute to the same Fourier mode of
	$\Pi_{ij}^{\rm pass}$. To resolve $T^Q_J$ by nematic shell, we need to decide which shells of $Q$
	a given contribution to $\Pi_{ij}^{\rm pass}$ comes from. We do this by writing
	$\Pi_{ij}^{\rm pass}$ as a polynomial in $Q$.
	
	In 2D, with $Q$ being symmetric and traceless, the passive stress reduces to
	\begin{equation}
		\Pi^{\rm pass}_{ij}=-\xi H_{ij}+2\xi\,(Q\!:\!H)\,Q_{ij}
		-K\,\partial_iQ_{kl}\,\partial_jQ_{kl}+[Q,H]_{ij},
		\label{eq:Pass2D}
	\end{equation}
	where $Q\!:\!H=Q_{kl}H_{lk}$ and $[A,B]=AB-BA$. The molecular field can be written as
	$H=\mathcal H^{[1]}+\mathcal H^{[3]}$ with $\mathcal H^{[1]}=- (A-K\nabla^2)Q$, 
	and $\mathcal H^{[3]}=-C(Q:Q)Q$. Then, we can substitute the above relations and
	write the passive stress as a sum of homogeneous polynomials in $Q$,
	\begin{equation}
		\Pi^{\rm pass}=\sum_n\Pi^{[n]},
	\end{equation}
	what obeys 
	\begin{equation}
		\Pi^{[n]}[\lambda Q]=\lambda^n\Pi^{[n]}[Q].
	\end{equation}
	Here,
	\begin{align}
		\Pi^{[1]}&=-\xi\,\mathcal H^{[1]}, \nonumber\\
		\Pi^{[2]}&=-K\,\partial_iQ_{kl}\partial_jQ_{kl}+[Q,\mathcal H^{[1]}], \nonumber\\
		\Pi^{[3]}&=-\xi\,\mathcal H^{[3]}+2\xi\,(Q\!:\!\mathcal H^{[1]})\,Q, \nonumber\\
		\Pi^{[4]}&=0,
		\label{eq:degrees}\\
		\Pi^{[5]}&=2\xi\,(Q\!:\!\mathcal H^{[3]})\,Q. \nonumber
	\end{align}
	
	Each term $\Pi^{[n]}$ is a product of $n$ factors of $Q$. We can write it as
	$\Pi^{[n]}[Q]=M_n[Q,\ldots,Q]$, where $M_n$ is a symmetric function that is
	linear in each of its $n$ arguments. To find the part of the stress that
	comes from nematic shell $I$, we replace one of the $n$ factors by $Q^{(I)}$
	and keep the full field $Q$ in all the others,
	\begin{align}
		\Pi^{\rm pass}_{(I)}\equiv\sum_nM_n[Q,\ldots,Q,Q^{(I)}]
		=\sum_n\frac1n\frac{\mathrm{d}}{\mathrm{d}\epsilon}\Pi^{[n]}[Q+\epsilon Q^{(I)}]\Big|_{\epsilon=0}.
	\end{align}
	The second equality follows from the symmetry of $M_n$ (Euler's theorem for
	homogeneous functions). It gives equal weight $1/n$ to each of the $n$
	factors of $Q$ in a degree-$n$ term. We use the same rule for the molecular
	field, 
	\begin{equation}
		\mathcal H^{[n]}_{(I)}\equiv\frac1n\frac{\mathrm{d}}{\mathrm{d}\epsilon}
		\mathcal H^{[n]}[Q+\epsilon Q^{(I)}]\big|_{\epsilon=0}.
	\end{equation}
	
	The passive transfer from velocity shell $J$ to
	the nematic field, through the part of the stress attributed to nematic shell
	$I$, is defined as
	\begin{equation}
		T^Q_{IJ}\equiv\int\Pi^{\rm pass}_{(I)ij}\,\partial_ju_i^{(J)}
		=-\sum_{\bm k\in S_J}\mathrm{Re}\!\left[ik_j\,\hat\Pi^{\rm pass}_{(I)ij}(\bm k)\,\hat u_i^{*}(\bm k)\right].
	\end{equation}
	Since $M_n$ is linear in its last argument and
	$Q=\sum_IQ^{(I)}$, we have $\sum_I\Pi^{\rm pass}_{(I)}=\Pi^{\rm pass}$. 
	Therefore,
	\begin{equation}
		\sum_IT^Q_{IJ}=T^Q_J,\qquad \sum_{I,J}T^Q_{IJ}=T_Q,
	\end{equation}
	and hence the shell-resolved transfer is consistent with the global budget.

	\section{Additional Figures}
	Find the additional figures below.
	\begin{figure}
		\centering
		\includegraphics[width=0.75\linewidth]{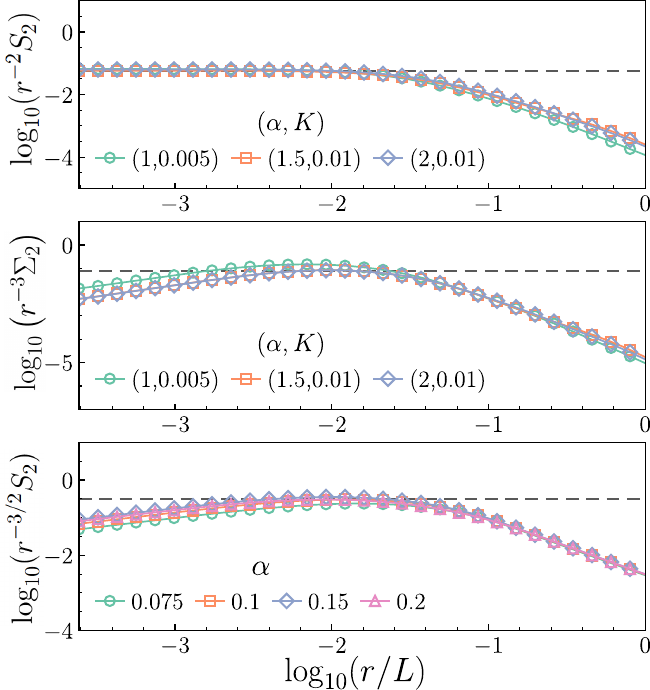}
		\caption{
			Second order Eulerian velocity scaling exponents for different regimes. 
			(Top) Log-log plot of compensated equal-time second order velocity structure 
			function (first difference) versus normalised separation $r/L$ in the Stokes limit.
			(Middle) Log-log plot of compensated equal-time second order velocity structure 
			function (second difference) versus normalised separation $r/L$ in the Stokes limit.
			(Bottom) Log-log plot of compensated equal-time second order velocity structure 
			function (first difference) versus normalised separation $r/L$ for inertial active nematics
			in IDC phase.
			Horizontal dashed line is a guide to eye for a plateau.
		}
		\label{fig:S5}
	\end{figure}
	
	\begin{figure}
		\centering
		\includegraphics[width=\linewidth]{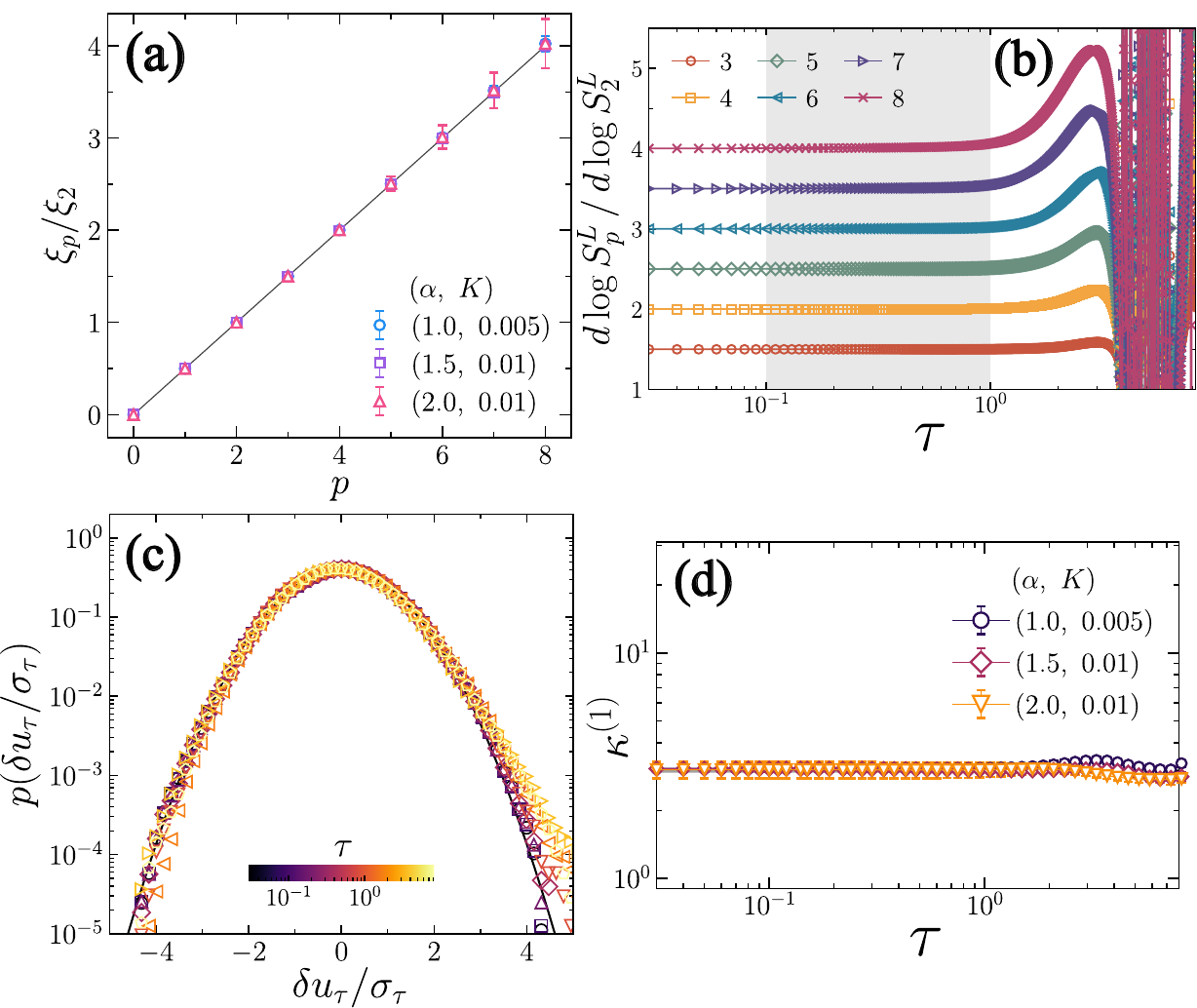}
		\caption{
			Lagrangian first-difference statistics in the Stokes limit. (a) Lagrangian first-difference velocity scaling exponents of obtained using ESS for different $(\alpha,K)$ pairs (see legend). Solid line denotes the non-intermittent, monofractal prediction.
			(b) Local slope of first-difference Lagrangian velocity 
			structure functions (under ESS assumption) as a function
			of time lag $\tau$. The shaded region depicts fitting regime. 
			(c) Probability distribution function (p.d.f.) of normalised (by their individual standard deviation) first-difference Lagrangian velocity increments corresponding to different time lags $\tau$ (colors in log scale).
			Solid curve denotes Gaussian distribution.
			(d) Kurtosis of first-difference Lagrangian velocity increments as a function of time lag $\tau$ for different $(\alpha,K)$ pairs (see legend). Solid horizontal line denote $\kappa^{(1)}=3$ which is the
			Gaussian prediction. Panel (b) and (c) are shown for $(\alpha,K)=(1.0,0.005)$.
		}
		\label{fig:S1}
	\end{figure}

	\begin{figure}
		\centering
		\includegraphics[width=\linewidth]{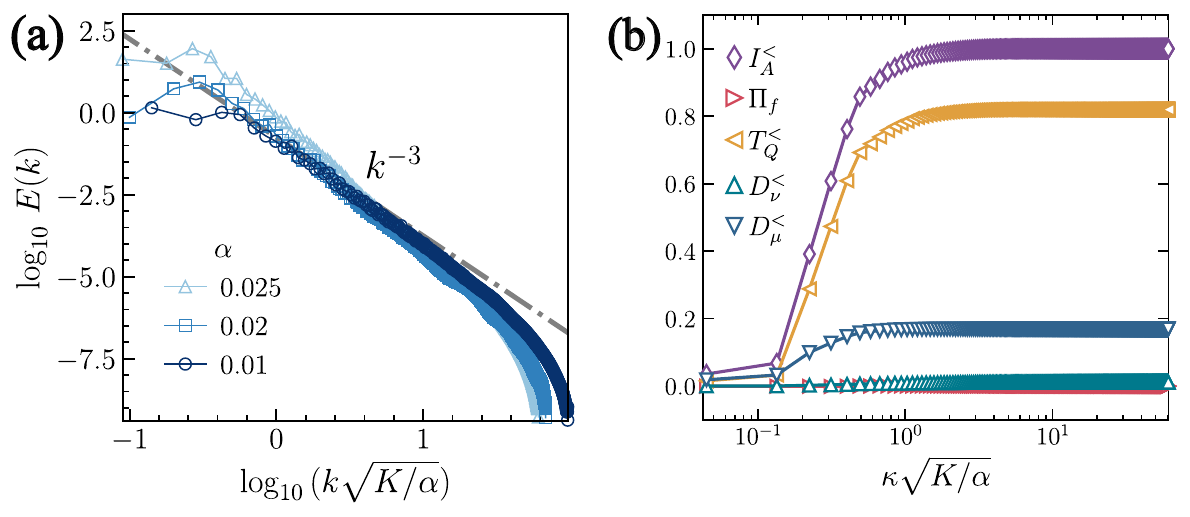}
		\caption{
			Kinetic energy spectra and cumulative energy budget of inertial active nematics in IDD phase. 
			(a) Main: Log-log plot of normalised (by total energy) energy spectra $E(k)$ versus $k\sqrt{K/\alpha}$ for different $\alpha$. The dashed-dot line correspond to $k^{-3}$ scaling. 
			(b) Main : Linear-log plot of different cumulative budget contributions (see legend) as a function of $\kappa\sqrt{K/\alpha}$ of $\alpha=0.01$. All cumulative contributions are normalised by $\varepsilon_{\rm act}$ (defined in main text).
		}
		\label{fig:S3}
	\end{figure}

	\begin{figure}
		\centering
		\includegraphics[width=\linewidth]{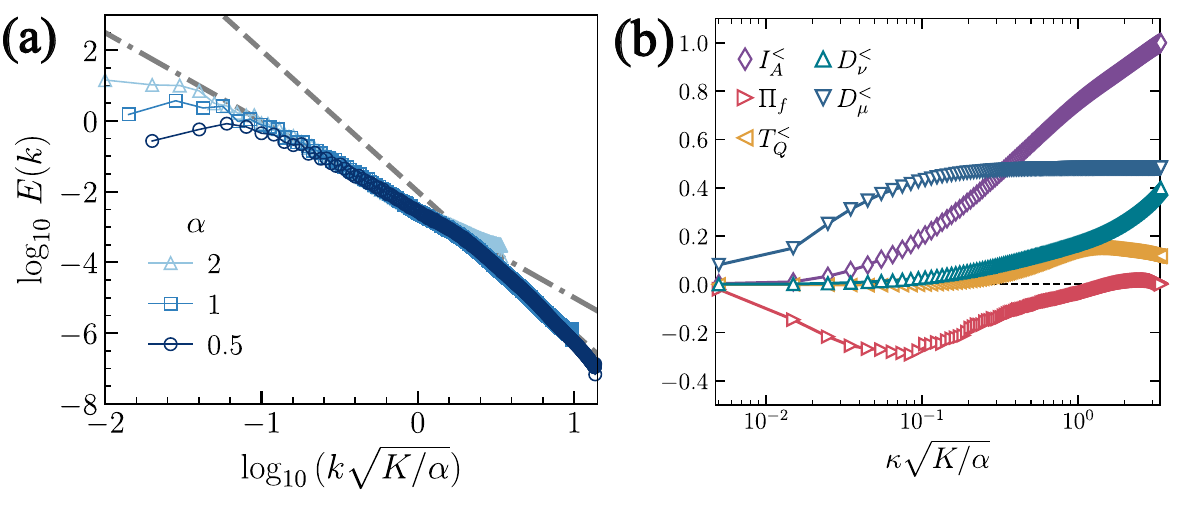}
		\caption{
			Kinetic energy spectra and cumulative energy budget of inertial active nematics in IVC phase. 
			(a) Main: Log-log plot of normalised (by total energy) energy spectra $E(k)$ versus $k\sqrt{K/\alpha}$ for different $\alpha$. The dashed line correspond to $k^{-4}$ and the dashed-dot line denote $k^{-5/2}$ scaling. 
			(b) Main : Linear-log plot of different cumulative budget contributions (see legend) as a function of $\kappa\sqrt{K/\alpha}$ of $\alpha=2.0$. All cumulative contributions are normalised by $\varepsilon_{\rm act}$ (defined in main text).
			The data for $\alpha=2$ is under-resolved, and therefore its spectrum rises which can be also seen through its cumulative contributions.
		}
		\label{fig:S4}
	\end{figure}

	\begin{figure}
		\centering
		\includegraphics[width=\linewidth]{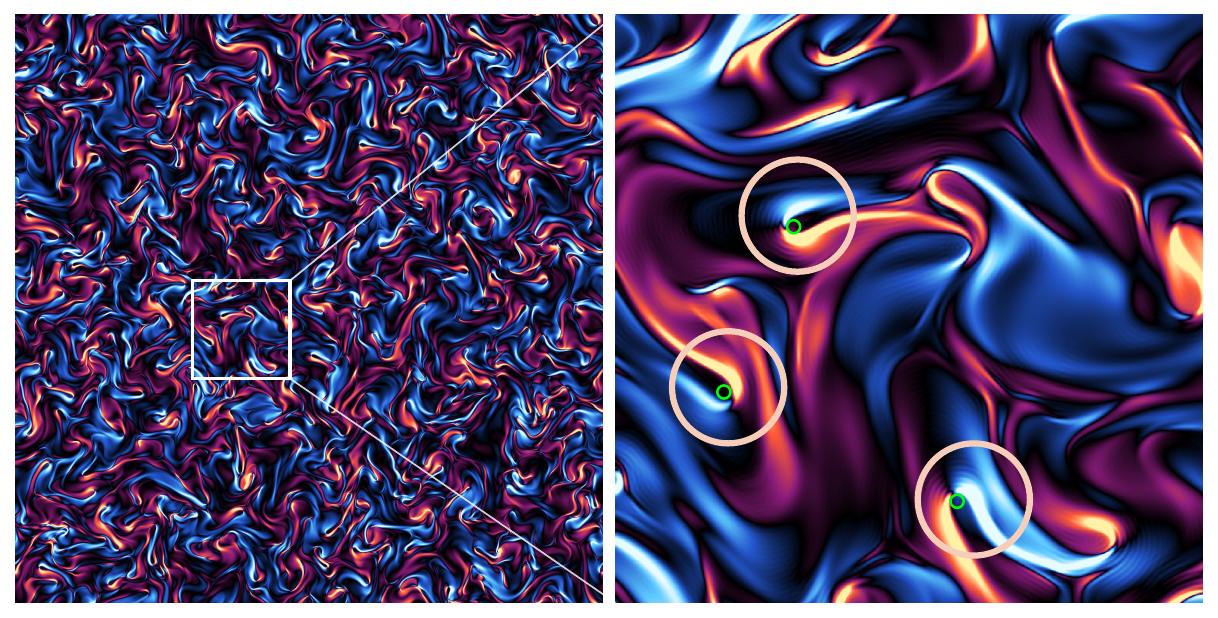}
		\caption{Flow organisation in the IDC phase. (Left) Pseudo-color plot of the
			vorticity, normalised by its rms value, for inertial active nematics at
			$\alpha=0.2$ in a domain of size $L=10\pi$. The white box marks the region
			shown on the right. (Right) Zoom of the boxed region. Green circles mark
			the cores of $+1/2$ defects, and the larger pink circles mark the
			surrounding region of each defect. Each $+1/2$ defect propels itself and drives a
			local jet, which appears as an elongated vorticity patch with
			oppositely signed lobes.
		}
		\label{fig:S2}
	\end{figure}
\end{document}